\documentclass[letterpaper,journal]{IEEEtran}
\usepackage[T1]{fontenc}

\usepackage{amsmath,amssymb,amsthm}
\usepackage{algorithmic}
\usepackage{algorithm}
\usepackage{array}
\usepackage{stfloats}
\usepackage{graphicx}
\usepackage{cite}
\usepackage[switch]{lineno}
\usepackage{microtype}
\usepackage{booktabs}
\usepackage{tabularx}
\usepackage{multirow}

\theoremstyle{plain}
\newtheorem{theorem}{Theorem}[section]
\theoremstyle{definition}
\newtheorem{assumption}[theorem]{Assumption}
\theoremstyle{remark}
\newtheorem{remark}[theorem]{Remark}

\begin{document}

\title{Structured Brain-to-Image Decoding via Manifold Alignment}
\title{Structured Brain-to-Image Decoding via Manifold Alignment}

\author{%
Zhiqi~Lin$^{1}$,
Yanning~Wu$^{2}$,
Wei~Chen$^{2}$,
Delu~Zeng$^{3,*}$,\\
Qibin~Zhao$^{4}$,
Min~Chen$^{1,*}$,
and Jonathan~M.~Garibaldi$^{5}$%
\thanks{%
$^{*}$Corresponding authors: Delu Zeng
(e-mail: dlzeng@scut.edu.cn) and Min Chen
(e-mail: minchen@ieee.org).%
}%
\thanks{%
$^{1}$Zhiqi Lin and Min Chen are with the School of Computer
Science and Engineering, South China University of Technology,
Guangzhou 510006, Guangdong, China
(e-mail: 202311089192@mail.scut.edu.cn; minchen@ieee.org).%
}%
\thanks{%
$^{2}$Yanning Wu and Wei Chen are with the School of Mathematics,
South China University of Technology,
Guangzhou 510641, Guangdong, China
(e-mail: 202330401522@mail.scut.edu.cn;
maweichen@mail.scut.edu.cn).%
}%
\thanks{%
$^{3}$Delu Zeng is with the School of Electronics and Information
Processing, South China University of Technology,
Guangzhou 510640, Guangdong, China
(e-mail: dlzeng@scut.edu.cn).%
}%
\thanks{%
$^{4}$Qibin Zhao is with the RIKEN Center for Advanced
Intelligence Project, Tokyo 1030027, Japan
(e-mail: qibin.zhao@riken.jp).%
}%
\thanks{%
$^{5}$Jonathan M. Garibaldi is with the School of Computer Science,
University of Nottingham, Nottingham NG8 1BB, United Kingdom
(e-mail: jon.garibaldi@nottingham.edu.cn).%
}%
}

\maketitle

\begin{abstract}
Decoding visual information from human brain activity into images remains a challenging problem. Existing deep learning approaches often rely on end-to-end regression, which lacks a formalization of the structural assumptions underlying effective decoding. To bridge this gap, this paper presents a structured mathematical formulation of brain-to-image reconstruction based on structured mappings between representation spaces. We model brain activity measurements, latent visual representations, and generative latents as structured representational spaces and analyze their relationships using concepts from differential geometry. Specifically, we formalize the brain observed manifold, latent visual manifold, and latent generative manifold, and study their connections through smooth mappings and local injectivity assumptions motivated by the notion of immersion. This formulation yields a composite mapping interpretation and a local structural consistency result, offering theoretical insight into how and under what modeling assumptions regression-based decoding can be understood as supporting locally well-behaved correspondence between neural and generative representations. After that, we implement \textbf{M}anifold-\textbf{A}ligned \textbf{M}apper (M$^2$A), which approximates the structured mapping using representation decomposition and regression, followed by lightweight generator adaptation via Low-Rank Adaptation. Experiments demonstrate improved latent prediction accuracy and competitive semantic reconstruction quality compared to prior methods.
\end{abstract}

\begin{IEEEkeywords}
Brain-to-image reconstruction, Neural decoding, Generative models, Manifold alignment
\end{IEEEkeywords}

\section{Introduction}
\label{sec:intro}

Reconstructing images from human brain signals remains a central challenge in computational neuroscience and machine learning \cite{fujiwara2009estimating}.  Recent advances have demonstrated that deep learning methods, particularly those leveraging generative models, can decode brain signals into image features to produce recognizable images \cite{schoenmakers2013linear, shen2019end}. However, most existing approaches often rely on learning direct, end-to-end mappings from brain activity to pixels or feature spaces of a generator. Although empirically effective, such methods provide limited formalization of the structural assumptions underlying the decoding process and lack a unified mathematical formulation \cite{mai2024brain}. This raises a central question: how can the structural relationship between brain activity patterns and the latent spaces used by modern generative models be formally formulated?

Answering this question is challenging because most existing methods learn mappings from brain activity to pixel space or intermediate feature embeddings. As a result, the learned decoding is largely data-driven and not designed to explicitly model the relationship between neural representations and generative latent geometry \cite{st2018generative,lin2022mind,koide2023mental}.  Consequently, existing evaluations often emphasize prediction fidelity, while offering limited analysis of how the decoder respects the structure of the generation process. This gap motivates the formulation of a framework that explicitly models the mapping structure between neural representations and generative latent spaces, enabling analysis of their local properties beyond predictive accuracy.

One natural candidate for such structural assumptions is manifold geometry. Prior work suggests that both neural activity and the latent representations of modern generative models can exhibit low-dimensional structure \cite{perich2025neural,dai2021manifold,shao2018riemannian}. This motivates viewing brain-to-image decoding as learning a structured correspondence between representation spaces, where the decoder can be analyzed as a composition of mappings with meaningful local properties.

Building on this view, we develop a unified theoretical and computational framework that formulates brain-to-image reconstruction as a structured correspondence problem between representation spaces.  We first introduce formal definitions of the brain observed manifold, latent visual manifold, and latent generative manifold, and analyze their relationships through smooth mappings with local injectivity properties based on the notion of immersion. Within this formulation, we derive a local structural consistency result for the resulting composite mapping, which provides a principled basis for analyzing how regression-based decoding pipelines can support stable correspondence under standard smoothness assumptions. After that, we implement \textbf{M}anifold-\textbf{A}ligned \textbf{M}apper (M$^2$A), which approximates the structured correspondence via representation decomposition and regression, and incorporates lightweight generator adaptation to improve robustness to imperfect latent predictions. The main contributions of this work can be summarized as,

\begin{enumerate}
    \item This work establishes a unified mathematical formulation that models brain-to-image reconstruction as a structured correspondence problem across multiple representational spaces. The proposed framework makes explicit the structural assumptions that are often implicit in existing decoding methods, providing a principled basis for analyzing brain-to-image models.

    \item Within this formulation, we introduce a hierarchical representation structure comprising the brain observed manifold, the latent visual manifold, and the latent generative manifold, and analyze their relationships through smooth mappings under immersion assumptions. We derive a Local Structural Consistency result for the resulting composite mapping, which characterizes when and how regression-based decoding pipelines can support stable, locally well-behaved correspondence between neural and generative representations under standard smoothness assumptions.

    \item We implement our framework as the Manifold-Aligned Mapper (M$^2$A). The method employs PCA to obtain a low dimensional estimator of brain measurements, followed by a regression-based mapping to the latent generative space, and incorporates lightweight generator adaptation via Low Rank Adaptation (LoRA). Together, these components provide a practical realization of the theoretical formulation.

\end{enumerate}

\section{Related Work}
\label{sec:relaed}

\subsection{Neural Decoding and Brain-to-Image Reconstruction}

Reconstructing visual stimuli from human brain activity has long been a key problem in computational neuroscience. Early studies combined encoding models with Bayesian inversion, showing that coarse brain activity patterns could be decoded and proving the basic feasibility of visual reconstruction \cite{naselaris2009bayesian}. However, these approaches depended on handcrafted features and low-level filters, which limited both the expressiveness and interpretability of the results.

With the adoption of deep neural networks, subsequent studies decoded brain activity into CNN feature spaces, revealing correspondences between network layers and visual cortical areas and enabling the reconstruction of both perceived and imagined images \cite{kay2008identifying,beliy2019voxels,zheng2020decoding,shen2019deep}. More recently, diffusion-based generative models have substantially advanced neural image reconstruction. Takagi and Nishimoto \cite{takagi2023high} presented an influential approach for reconstructing high-resolution visual images from fMRI activity using a pretrained latent diffusion model. By decoding neural responses into the image latent representations and textual conditioning features of Stable Diffusion, their work demonstrated an effective brain-to-image reconstruction pathway. In addition, several methods map fMRI responses to the visual and semantic representations of Stable Diffusion, producing high-quality and semantically aligned reconstructions \cite{scotti2023reconstructing,ozcelik2023natural}. Extensions incorporating text embeddings, cross-attention, hierarchical latent representations, or visual-feature guidance further enhance robustness and alignment \cite{lu2023minddiffuser,guo2024mindldm,lan2023seeing,mai2023unibrain, li2025neuraldiffuser, ma2025brainclip}. Despite these advances, existing approaches primarily focus on predictive performance, leaving the geometric structure underlying neural--latent alignment less explicitly characterized. This motivates the development of a more principled framework for brain-to-image reconstruction.

\subsection{Manifold Representations and Cross-Manifold Correspondence}

Recent studies suggest that both neural activity and visual representations in deep generative models reside on low-dimensional manifolds. In neuroscience, manifold-based analyses have been widely used to characterize how neural populations encode object identity, invariances, and hierarchical transformations, revealing smooth and structured representational geometry in visual cortex \cite{dicarlo2007untangling,kriegeskorte2013representational,chang2017code,kriegeskorte2008representational}.

A similar geometric structure characterizes the latent spaces of modern generative models. The latent representations of GANs and VAEs form smooth manifolds where semantic factors correspond to locally linear directions \cite{upadhyay2019robust,pan2023drag,zheng2022learning,miolane2020learning}. Diffusion models also operate on structured manifolds, where local geometry governs semantic interpolation and sampling dynamics \cite{he2023manifold,li2024spd, lin2025reciprocalla}. Analyses further show that trained generators implicitly encode high-level conceptual organization within their latent spaces \cite{loaiza2024deep,pidstrigach2022score,ventura2024manifolds, fu2017removing}.

Despite these insights, most brain-to-image reconstruction methods rely on direct mappings from neural signals to generator features, without explicitly modeling the geometric structure underlying neural and visual representations. This motivates a more principled, geometry-aware framework for analyzing brain-to-image decoding.

In this work, we propose a unified theoretical framework that reframes brain-to-image reconstruction from a geometric perspective. By introducing structured representation spaces and analyzing their relationships, our approach offers a principled view of how decoding can be understood as correspondence between manifolds. This framework is further implemented in a practical algorithm, highlighting the importance of preserving representational geometry in brain-to-image decoding.

\begin{figure*}[t]
    \centering
    \includegraphics[width=\textwidth]{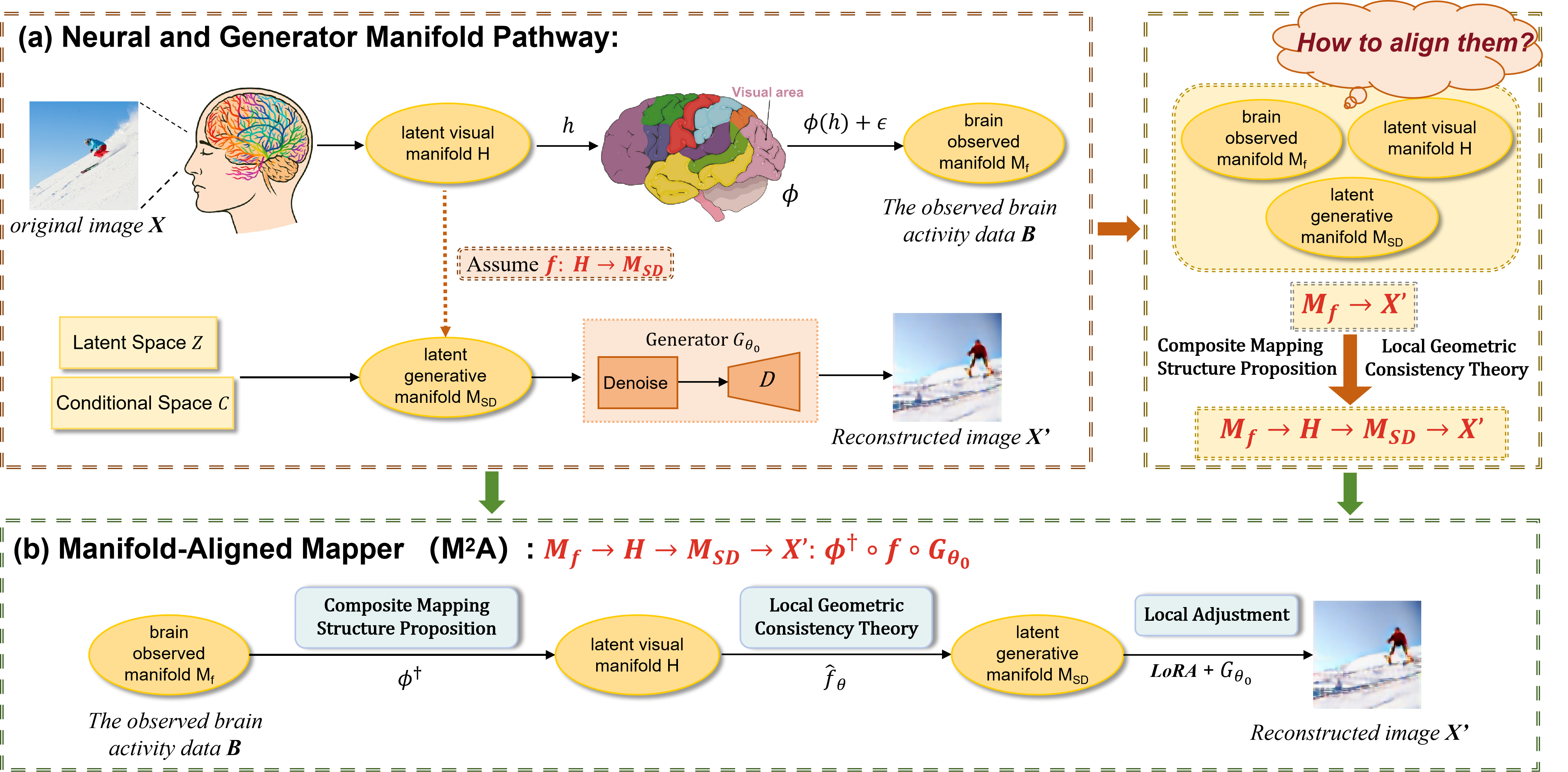}
    \caption{\textbf{Overview of our framework.} As shown in figure (a), we separately model the neural pathway and the generative pathway, introducing the latent visual manifold, the brain observed manifold, and the latent generative manifold, and formulating brain-to-image reconstruction as a structured correspondence across these representation spaces. Figure (b) presents how this theoretical framework is translated into a practical procedure through \textbf{M}anifold-\textbf{A}ligned \textbf{M}apper (M$^2$A).}
    \label{fig:f1}
\end{figure*}

\section{Theoretical Framework}
\label{sec:formatting}

In this section, we present the theoretical framework underlying our approach, which introduces a set of structured modeling assumptions for brain-to-image decoding. An overview of the framework is shown in Fig.~\ref{fig:f1}.

\subsection{Symbol table}
Table \ref{tab:symbols} provides an overview of the symbols used throughout the paper. The notation is organized to reflect the structure of the proposed manifold alignment framework for brain-to-image reconstruction.

\begin{table}[t]
\centering
\caption{Notation and Symbol Definitions}
\label{tab:symbols}
\begin{tabularx}{\linewidth}{@{}>{\raggedright}p{1cm}>{\raggedright\arraybackslash}X@{}}
\toprule
Symbol & Description\\
\midrule
$\mathcal{X}$ & Space of natural images \\
$x \in \mathcal{X}$ & Natural image (visual stimulus) \\

$\mathcal{H}$ & Latent visual representation space, modeled as a smooth manifold \\
$h \in \mathcal{H}$ & Latent visual representation associated with a stimulus \\

$\mathcal{B}$ & Brain activity observation space (voxel space) \\
$b \in \mathcal{B}$ & Observed brain activity\\

$\phi$ & Observation map from latent visual representations to voxel space, $\phi: \mathcal{H} \to \mathcal{B}$ \\
$\mathcal{M}_f$ & Brain observed manifold, defined as $\mathcal{M}_f := \phi(\mathcal{H}) \subset \mathcal{B}$ \\

$\phi^{\dagger}$ & Estimator of latent visual representations from brain observations, $\phi^{\dagger}: \mathcal{B} \to \mathcal{H}$ \\

$\mathcal{Z}$ & Latent feature space of the diffusion model \\
$z \in \mathcal{Z}$ & Diffusion latent feature representation \\

$\mathcal{C}$ & Conditioning space of the diffusion model \\
$c \in \mathcal{C}$ & Textual or semantic conditioning representation \\

$\mathcal{M}_{SD}$ & Latent generative representation space (modeled as a manifold), $\mathcal{M}_{SD} \subset \mathcal{Z} \times \mathcal{C}$ \\

$G_{\theta_0}$ & Pretrained text-to-image diffusion generator, $G_{\theta_0}: \mathcal{M}_{SD} \to \mathcal{X}$ \\

$E_{\mathrm{SD}}$ & Image encoder of the diffusion model \\
$E_{\mathrm{Text}}$ & Text encoder of the diffusion model \\
$\mathrm{Desc}(x)$ & Textual description or caption associated with image $x$ \\

$f$ & Neural-to-generative correspondence map, $f: \mathcal{H} \to \mathcal{M}_{SD}$ \\

$\hat{f}_{\theta}$ & Learned parametric approximation of $f$ \\
$f_{\mathrm{PCA}}$ & PCA-based linear estimator used to instantiate $\phi^{\dagger}$ \\
$\hat{h}$ & Inferred latent visual representation, $\hat{h} = \phi^{\dagger}(b)$ \\

$T$ & Brain-to-latent mapping, $T: \mathcal{M}_f \to \mathcal{M}_{SD}$ \\
\bottomrule
\end{tabularx}
\end{table}

\subsection{Geometric Structure of Neural Representations}

Let $\mathcal{X}$ denote the space of natural images, where each image $x \in \mathcal{X}$ corresponds to an external visual stimulus. We introduce a latent visual representation $h \in \mathcal{H}$ to represent the brain visual response to $x$, where $\mathcal{H}$ serves as a low-dimensional latent representation space used for modeling and analysis. This latent visual state can be expressed through measurable voxel responses $b \in \mathcal{B}$, where $\mathcal{B}$ denotes the voxel-level observation space. We define the brain observed representation set $\mathcal{M}_f \subset \mathcal{B}$ as the set $\phi(\mathcal{H})$ of noiseless observations in voxel space.

\begin{assumption}{\textbf{Structured Neural Representation and Observation Model.}}
\label{as1}

We assume that, under a given experimental paradigm and stimulus ensemble,  brain responses to natural images can be described by a low-dimensional structured latent visual representation $h \in \mathcal{H}$, where $\mathcal{H}$ can be modeled as a smooth manifold for local analysis. The fMRI voxel response $b \in \mathcal{B}$ is generated from $h$ through a noisy observation process:
\begin{equation}
    b = \phi(h) + \epsilon, \quad h \in \mathcal{H}, \ \epsilon \sim \mathcal{N}(0, \Sigma_\epsilon),
\end{equation}
where $\phi: \mathcal{H} \to \mathcal{B}$ is a smooth map and $\epsilon$ denotes observation noise. Locally on the data support, $\phi$ is assumed to be non-degenerate. The resulting set of noiseless observations forms the brain observed manifold $\mathcal{M}_f := \phi(\mathcal{H}) \subset \mathcal{B}$.

\end{assumption}

This modeling assumption is consistent with evidence in computational neuroscience, suggesting that high-level visual representations exhibit low-dimensional structure and smooth variation under naturalistic stimuli \cite{sorscher2022neural, badre2021dimensionality}. Furthermore, the distinction between an underlying smooth manifold and its noisy observations is well established in statistical manifold learning, where measurements are commonly modeled as latent samples on a manifold corrupted by additive noise \cite{genovese2012manifold,fefferman2018fitting,fefferman2025fitting}.

\subsection{Geometric Structure of Generative Representations}

A pretrained text-to-image diffusion model $G_{\theta_0}$ defines two latent spaces: a latent space $\mathcal{Z}$ that captures visual features of generated images, and a conditioning space $\mathcal{C}$ that encodes textual or semantic prompts.
Given an image $x$, its corresponding latent feature and textual embedding are obtained through,
\begin{equation}
z = E_{\mathrm{SD}}(x) \in \mathcal{Z}, \qquad
c = E_{\mathrm{Text}}(\mathrm{Desc}(x)) \in \mathcal{C},
\end{equation}
where $E_{\mathrm{SD}}$ is the image encoder of the diffusion model and $E_{\mathrm{Text}}$ is the text encoder applied to the caption or description $\mathrm{Desc}(x)$ of the same image. To facilitate structured analysis of the generative process, we model the subset of latent codes in $\mathcal{Z}\times\mathcal{C}$ that give rise to valid image generations as a structured latent representation space, denoted by $\mathcal{M}_{SD}$. This abstraction allows us to reason about how variations in latent codes are transformed by the generator.

\begin{assumption}{\textbf{Structured Generative Latent Representation.}}
\label{as2}
We consider a pretrained text-to-image diffusion model $G_{\theta_0}$ with latent spaces $\mathcal{Z}$ and $\mathcal{C}$. We assume that the subset of latent codes $(z,c)\in\mathcal{Z}\times\mathcal{C}$ that correspond to valid image generations admits a low-dimensional representation, which we model as a smooth manifold $\mathcal{M}_{SD}$ for local analysis. The generator induces a smooth mapping
\begin{equation}
    G_{\theta_0}: \mathcal{M}_{SD} \rightarrow \mathcal{X},
\end{equation}
and we assume that in neighborhoods of typical latent codes, the differential of $G_{\theta_0}$ is non-degenerate, so that small perturbations in latent space induce meaningful variations in the generated images.
\end{assumption}

This assumption is supported by empirical observations of diffusion models, whose latent spaces display coherent and semantically smooth organization \cite{tang2024adaptivity}. Small variations to latent codes typically induce smooth and meaningful variations in the generated images, indicating the presence of an underlying low-dimensional manifold. In addition, prior studies have shown that diffusion generators behave locally as smooth mappings \cite{ho2020denoising,park2023understanding}.

\subsection{Manifold Correspondence}

After introducing $\mathcal{H}$, $\mathcal{M}_f$, and $\mathcal{M}_{SD}$ as representation spaces for local analysis, we next specify the mapping structure that connects neural observations to generative latents.

Most brain-to-image datasets provide paired observations $(b, x)$, along with latent variables derived from generative models. Under these modeling assumptions, we formulate brain-to-image decoding as learning a structured mapping from neural observations to generative latent representations,
\begin{equation}
    T: \mathcal{M}_f \subset \mathcal{B} \rightarrow \mathcal{M}_{SD} \subset (\mathcal{Z}\times\mathcal{C}),
\end{equation}
In this formulation, brain-to-image reconstruction is treated as an estimation problem in manifold-structured representation spaces $\mathcal{M}_f$ and $\mathcal{M}_{SD}$, rather than a direct prediction in pixel space. Our objective is to learn a correspondence between neural representations and generative latents that is locally well-behaved, in the sense that it avoids degeneracy and supports locally one-to-one variation. Formally, the objective is to approximate the composed mapping,
\begin{equation}
G_{\theta_0} \circ T : \mathcal{M}_f \rightarrow \mathcal{X},
\end{equation}
where $T$ denotes the brain--to--latent estimator and $G_{\theta_0}$ is the pretrained diffusion image generator. For this objective, we further assume that there exists a smooth immersion $f: \mathcal{H} \rightarrow \mathcal{M}_{SD}$,
\begin{assumption}{\textbf{Structured Neural-to-Generative Correspondence (Immersion).}}
\label{as3}
We assume that there exists a smooth mapping $f: \mathcal{H} \to \mathcal{M}_{SD}$ that is an immersion. Its differential is injective at each $h\in\mathcal{H}$. In particular, $f$ maps each latent visual representation $h$ to a corresponding generative latent representation:
\begin{equation}
    f(h) \in \mathcal{M}_{SD}.
\end{equation}
\end{assumption}
This assumption is motivated by the observation that modern generative models encode semantic variation along smooth, locally distinguishable directions in latent space. Under this modeling perspective, the neural-to-generative correspondence is naturally required to be locally non-degenerate. This assumption provides a principled way to enforce local non-degeneracy in the mapping from neural representations to generative latents, supporting locally consistent correspondence between representation spaces \cite{boumal2023introduction}. Under such a correspondence, latent visual representations mapped through $f$ are aligned with valid generative latents, making decoding through the generator $G_{\theta_0}$ well-defined. Based on the assumptions \ref{as1} to \ref{as3}, we have,

\begin{remark}{\textbf{Composite Mapping Structure.}}
\label{rmk1}
Under the modeling assumptions introduced above, the target mapping
$T: \mathcal{M}_f \subset \mathcal{B} \to \mathcal{M}_{SD} \subset (\mathcal{Z}\times\mathcal{C})$
can be interpreted as the composition of an estimator
$\phi^{\dagger}: \mathcal{B} \to \mathcal{H}$
and a correspondence mapping
$f: \mathcal{H} \to \mathcal{M}_{SD}$:
\[
T(b) \approx f\big(\phi^{\dagger}(b)\big),
\]
where $\phi^{\dagger}$ denotes an estimator of the latent visual representation from noisy observations $b$, and $f$ is the structured correspondence mapping in Assumption~3.
\end{remark}

To justify this interpretation, we first consider an idealized noiseless setting, i.e., $\epsilon = 0$, in which Assumption~\ref{as1} reduces to $b=\phi(h)$ and the brain observed manifold satisfies $\mathcal{M}_f=\phi(\mathcal{H})$. Under Assumptions 1--3 and standard local identifiability conditions, for each $h\in\mathcal{H}$ there exists a neighborhood $U\subset\mathcal{H}$ such that the observation map $\phi|_U$ is a smooth embedding. In particular, its differential has full rank on $U$ and $\phi$ is injective on $U$. By the constant rank theorem, $\phi(U)$ is a smooth submanifold of $\mathcal{B}$ and $\phi|_U:U\to\phi(U)$ admits a smooth local inverse $(\phi|_U)^{-1}$.

In the presence of observation noise, i.e., $b=\phi(h)+\epsilon$, the exact inverse $(\phi|_U)^{-1}$ is no longer directly applicable. Therefore, we introduce an estimator $\phi^{\dagger}:\mathcal{B}\to\mathcal{H}$ with the following property: for any $h \in U$ and small noise $\epsilon$, we want $\phi^{\dagger}(\phi(h) + \epsilon) \approx h$. In the noise-free case ($\epsilon=0$), this reduces to $\phi^{\dagger}(\phi(h)) = h$, meaning $\phi^{\dagger}$ restricts to the local inverse on $\phi(U)$. When the noise is small and $b$ lies sufficiently close to $\phi(U)$, $\phi^{\dagger}(b)$ provides a local estimate of the latent representation $h$.

Assumption \ref{as3} posits the existence of a smooth immersion $f:\mathcal{H}\to\mathcal{M}_{SD}$ that establishes a locally non-degenerate correspondence between latent visual representations and generative latent codes. Composing this correspondence with the latent estimator yields the structured decoding pathway
\[
T(b)\;\approx\; f\big(\phi^{\dagger}(b)\big),
\]
which supports the composite mapping interpretation.

This remark highlights a structured decoding pathway: first infer a latent visual representation from voxel observations via $\phi^{\dagger}$, then map it to generative latents via $f$.
We next characterize when the correspondence mapping $f$ is non-degenerate and locally one-to-one via a local structural consistency result.

\begin{theorem}{\textbf{Local Structural Consistency.}\\}
\label{theo1}
Assume $f:\mathcal{H}\to\mathcal{M}_{SD}$ is a smooth immersion. Then for any $h\in\mathcal{H}$, there exists a neighborhood $U$ of $h$ such that the restriction $f|_{U}:U\to f(U)\subset \mathcal{M}_{SD}$ is a smooth embedding. Equivalently, $f|_{U}$ is a diffeomorphism between $U$ and its image $f(U)$, so local neighborhoods in $\mathcal{H}$ correspond one-to-one to local neighborhoods in $f(\mathcal{H})$.
\end{theorem}

\begin{proof}
    Since $f$ is a smooth immersion, $df_h$ is injective for every $h\in\mathcal{H}$, and thus $\mathrm{rank}(df_h)=\dim(\mathcal{H})$. Moreover, since the differential depends continuously on $h$ and full-rankness is an open condition, there exists a neighborhood of each $h$ on which the rank of $df$ remains constant and equal to $\dim(\mathcal{H})$.

By the constant rank theorem, for any $h\in\mathcal{H}$ there exist coordinate charts around $h$ and around $f(h)$ in which $f$ takes the normal form of an inclusion map,
\[
(x_1,\ldots,x_d)\ \mapsto\ (x_1,\ldots,x_d,0,\ldots,0),
\]
where $d=\dim(\mathcal{H})$. In particular, this implies that there exists a neighborhood $U$ of $h$ such that $f|_U:U\to f(U)$ is a smooth embedding. Equivalently, $f|_U$ is a diffeomorphism between $U$ and its image $f(U)\subset\mathcal{M}_{SD}$, and therefore admits a smooth inverse on $f(U)$.
\end{proof}

Theorem~\ref{theo1} formalizes a local non-degeneracy property of $f$: in sufficiently small neighborhoods, $f$ is one-to-one and admits a smooth inverse on its image. Together with Remark~\ref{rmk1}, this yields a structured interpretation of brain-to-image decoding as latent inference followed by a locally well-behaved correspondence into the generative latent space.

\section{Computational Implementation}
Building on the theoretical framework established above, we now translate these concepts into a concrete computational pipeline, \textbf{M}anifold-\textbf{A}ligned \textbf{M}apper (M$^2$A). The implementation leverages established techniques in diffusion-based brain reconstruction, including regression-based neural feature decoding and pretrained diffusion-based image synthesis \cite{takagi2023high}. Within the mathematical formulation, M$^2$A organizes the decoding procedure into three complementary components: PCA-based estimation of latent visual representations, regression-based learning of the correspondence to generative latents, and lightweight generator adaptation through LoRA. Together, these components provide a practical realization of the proposed structured decoding framework.

\subsection{Approximation of the Latent Visual Manifold}

Directly learning a mapping from high-dimensional voxel observations $b\in\mathcal{B}$ to generative latents $\mathcal{M}_{SD}$ is challenging, due to noise and redundancy in voxel space. We therefore first construct a low-dimensional representation $\hat{h}$ to summarize the semantically relevant structure of brain activity. This design is consistent with Assumption \ref{as1}, which models voxel responses as arising from a smooth observation process $b=\phi(h)+\epsilon$ from an underlying latent representation space $\mathcal{H}$. Accordingly, $\hat{h}$ serves as a practical estimator of the latent representation $h$, corresponding to the inference step $\phi^{\dagger}$ in Remark \ref{rmk1}.

We use Principal Component Analysis (PCA) as a simple linear estimator of latent visual representations \cite{hotelling1933analysis}. Let $f_{\text{PCA}}: \mathcal{B} \to \mathbb{R}^d$ denote the projection onto the top-$d$ principal components, yielding the reduced representation $\hat{h} = f_{\text{PCA}}(b)$. Given the observed brain activity data matrix $\mathbf{B} = [b_1, \dots, b_n]^T$, the PCA projection is computed as,
\begin{equation}
    f_{\text{PCA}}(b) = \mathbf{V}_d^T b,
\end{equation}
where the columns of $\mathbf{V}_d \in \mathbb{R}^{V \times d}$ are the top-$d$ eigenvectors of the empirical  covariance matrix $\mathbf{B}^T\mathbf{B}$.

From a statistical perspective, PCA provides a compact representation of high-dimensional observations by capturing their dominant covariance structure, a principle closely related to low-dimensional latent variable estimation \cite{abdi2010principal,tipping1999probabilistic}. In our framework, $f_{\mathrm{PCA}}$ maps high-dimensional neural observations $b$ to a lower-dimensional representation $\hat{h}$, providing a practical approximation of latent visual representation estimation from noisy observations. This representation serves as the basis for subsequent correspondence learning between neural and generative representations.

\subsection{General Regression Framework}

After obtaining the PCA-reduced neural representation $\hat{h} = f_{\text{PCA}}(b)$, our objective is to learn a parametric mapping $\hat{f}_{\theta}$ that maps this inferred representation to the generative latent space. This stage corresponds to the neural-to-generative correspondence step in the structured decoding pathway described in Remark \ref{rmk1}. We formulate this as a general supervised regression problem.

Given a paired dataset $\mathcal{D} = \{(\hat{h}_i, y_i)\}_{i=1}^N$, where $y_i = (z_i, c_i) \in \mathcal{M}_{SD} \subset \mathcal{Z} \times \mathcal{C}$ denote the target generative latent variables, we learn model parameters $\theta$ by minimizing the mean squared error between predictions and targets,
\begin{equation}
    \hat{\theta} = \arg\min_{\theta} \frac{1}{N} \sum_{i=1}^N \| \hat{f}_{\theta}(\hat{h}_i) - y_i \|_2^2.
\end{equation}
Here, $\hat{f}_{\theta}: \mathbb{R}^{d}
\rightarrow Z\times C$ denotes the learned
parametric mapping, with its outputs transformed
back from the output PCA coordinates to the
original generative representation spaces. The learned mapping provides a computational approximation of the theoretical correspondence $f:H\rightarrow M_{\mathrm{SD}}$. Under squared-error regression, the population-optimal
predictor corresponds to the conditional expectation
$\mathbb{E}[y\mid\hat{h}]$.

In this work, we consider two representative estimators of $\hat{f}_{\theta}$ that reflect different assumptions about mapping complexity. Ridge regression serves as a direct voxel-to-latent linear baseline, modeling a global linear relationship between neural representations and generative latents \cite{hoerl1970ridge}. In contrast, a multilayer perceptron (MLP) provides a more flexible nonlinear mapping capable of capturing higher-order dependencies \cite{rumelhart1986learning}. The use of an MLP for this correspondence is supported by established approximation results
for multilayer feedforward networks, which demonstrate their capacity to approximate nonlinear mappings and, under suitable conditions, their derivatives \cite{hornik1990universal}. While both models optimize the same regression objective, they differ in representational capacity, allowing us to examine empirically how model complexity affects the quality of the neural-to-generative correspondence.

\begin{algorithm}[tb]
  \caption{Training Procedure of M$^2$A (Manifold-Aligned Mapping)}
  \label{alg}
  \begin{algorithmic}
    \STATE {\bfseries Input:} Training pairs $\{(b_i, x_i)\}_{i=1}^N$; pretrained generator $G_{\theta_0}$
    \STATE {\bfseries Output:} PCA-based latent estimator $\phi^{\dagger}$, correspondence model $\hat{f}_{\theta}$, adapted generator $G_{\theta}$

    \STATE {\bfseries Generative latent extraction:}
    \STATE Encode images $x_i$ into generative latents $(z_i, c_i)$ using pretrained encoders

    \STATE {\bfseries Latent visual inference (instantiation of $\phi^{\dagger}$):}
    \STATE Fit PCA on brain activity $\{b_i\}$ to obtain linear estimator $\phi^{\dagger}$
    \STATE Infer latent representations $h_i \leftarrow \phi^{\dagger}(b_i)$

    \STATE {\bfseries Neural-to-generative correspondence learning:}
    \STATE Train parametric map $\hat{f}_{\theta}$ using pairs $(h_i, (z_i, c_i))$

    \STATE {\bfseries Generator refinement via LoRA:}
    \STATE Adapt $G_{\theta_0}$ using LoRA on predicted latents to obtain $G_{\theta}$

    \STATE {\bfseries Return:} $\phi^{\dagger}, \hat{f}_{\theta}, G_{\theta}$
  \end{algorithmic}
\end{algorithm}

\subsection{Local Adjustment via Low-Rank Adaptation}

While the regression model $\hat{f}_{\theta}$ provides a mapping from inferred neural representations to the latent space of a pretrained diffusion model, the generator $G_{\theta_0}$ itself is trained independently of neural data and may not optimally interpret the predicted latent codes. As a result, even accurate latent predictions can lead to suboptimal image reconstructions when directly decoded by the frozen generator.

To address this issue, we introduce a lightweight fine-tuning step based on Low-Rank Adaptation (LoRA), which adapts the generator in a parameter-efficient manner to better accommodate the distribution of neural-predicted latent codes \cite{hu2022lora}. Let $G_{\theta_0}: \mathcal{M}_{SD} \to \mathcal{X}$ denote the pretrained generator. LoRA parameterizes the update to the selected generator weights as a low-rank modification $\Delta\theta = C D^\top$, where $C\in\mathbb{R}^{d\times r}$, $D\in\mathbb{R}^{d\times r}$, and $r \ll d$. The adapted generator is given by,

\begin{equation}
    G_{\theta} = G_{\theta_0 + \Delta\theta}.
\end{equation}
During fine-tuning, the pretrained diffusion weights are frozen, and only the LoRA parameters $(C,D)$ are optimized using the diffusion noise-prediction loss conditioned on the predicted semantic representation $\hat{c}$,
\begin{equation}
    \min_{C,D}\;
    \mathcal{L}_{\epsilon} =
    \mathbb{E}_{(b,x),t,\epsilon}
    \left[
    \left\|
    \epsilon -
    \epsilon_{\theta_0+CD^\top}(z_t,t,\hat{c})
    \right\|_2^2
    \right],
\end{equation}
where $z_t=\sqrt{\bar{\alpha}_t}z(x)+\sqrt{1-\bar{\alpha}_t}\epsilon$, $z(x)$ is the ground-truth image latent, $\hat{c}$ is the predicted semantic condition, and $\epsilon\sim\mathcal{N}(0,I)$. This adaptation enables the generator to accommodate neural-predicted conditions while preserving the pretrained weights.

This adaptation encourages the generator to produce images that are more consistent with the neural-predicted latent codes while remaining close to the original pretrained model. Importantly, the low-rank constraint limits the magnitude and scope of the modification, acting as a localized functional adjustment rather than a wholesale retraining of the generator. In this way, LoRA serves as a practical refinement step that improves reconstruction quality in the relevant latent regions encountered during neural decoding, without altering the overall behavior of the pretrained diffusion model.

\begin{figure}[t]
    \centering
    \includegraphics[width=\linewidth]{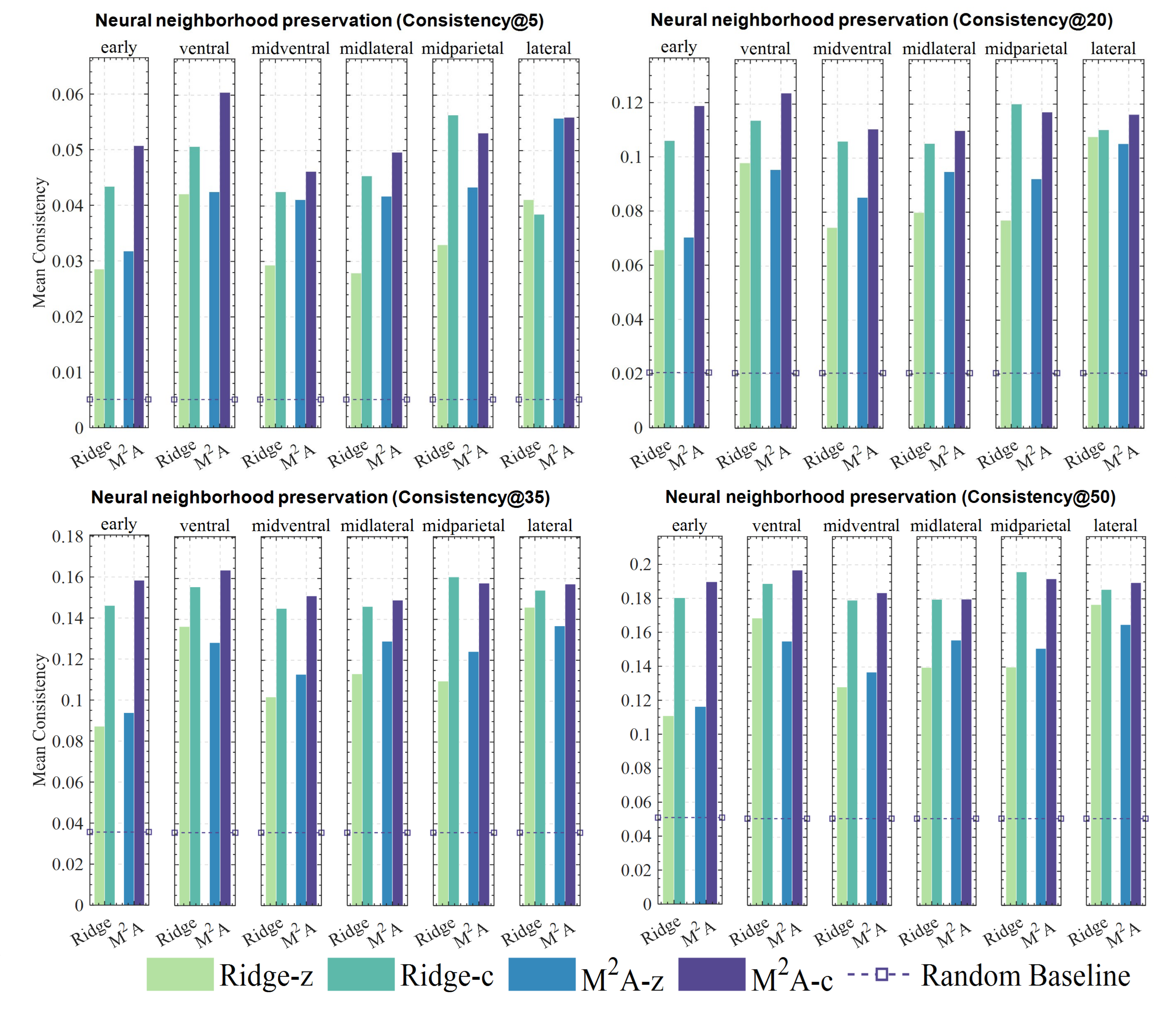}
    \caption{Comparison of Consistency@k across ROIs and neighborhood sizes. The suffixes -z and -c denote the image latent feature $z$ and semantic conditioning representation $c$. Dashed lines indicate the random baseline.}
    \label{exp4}
\end{figure}

\section{Experiment}
\subsection{Experimental Setup}
\textbf{Dataset:}
We conduct experiments on the Natural Scenes Dataset (NSD) \cite{allen2022massive}, a large-scale 7T fMRI dataset for modeling human visual representations.
Results are primarily reported on subject 01 (subj01), who viewed nearly 10,000 natural images from MS COCO across approximately 30--40 scanning sessions.
To assess multi-subject robustness, we additionally evaluate on subj02 and subj05.
For each subject, all subject-unique image--response pairs are used for training, and NSD-defined shared images are reserved for testing.

\noindent\textbf{Implementation Details: }
All experiments were conducted on a single NVIDIA GeForce RTX 3090 GPU. On the neural pathway, voxel responses are reduced to a $d{=}1024$ dimensional representation using PCA, instantiating the latent estimator $\phi^{\dagger}$. On the generative pathway, we extract two latent targets using Stable Diffusion v1.4. The semantic conditioning representation $c$ is obtained from the five MS COCO captions associated with each NSD image. Each caption is encoded using the CLIP ViT-L/14 text encoder of Stable Diffusion v1.4, producing a $77\times768$ token-level representation \cite{rombach2022high, radford2021learning}. The five representations are averaged to obtain $c\in\mathbb{R}^{59136}$. The image latent feature $z\in\mathbb{R}^{6400}$ is extracted using the pretrained VAE image encoder. Both components are processed sequentially using a RobustScaler and a StandardScaler before PCA reduction to 2048 dimensions. We learn the brain-to-latent correspondence using either ridge regression as a direct voxel-to-latent linear baseline or an MLP as the main regressor. Unless otherwise specified, all experiments use ventral ROIs to predict semantic condition $c$ and early visual ROIs to predict latent $z$. We apply LoRA to the Stable Diffusion U-Net's CrossAttention linear layers while freezing the original weights, using rank $r{=}8$ and scaling factor 8. At test time, the predicted $z$ and $c$ are mapped back to their original dimensions through inverse PCA and scaling transformations, and the text condition is obtained exclusively from fMRI predictions. Images are generated using the LoRA checkpoint saved at epoch 5. For image-to-image diffusion refinement, we use DDIM sampling with 55 configured inference steps and a denoising strength of 0.8 \cite{song2020denoising}.

\subsection{Neural Neighborhood Consistency Evaluation}
\label{sec:neural-consistency}
To evaluate whether the proposed framework preserves local neighborhood structure in neural representations, we compute \textbf{Consistency@k}, a k-nearest-neighbor (kNN) overlap metric.
For each ROI and each trial, we identify its $k$ nearest neighbors in the neural observation space (voxel responses) and in the predicted latent space, and define Consistency@k as the average fraction of overlapping neighbors between the two kNN sets. As a chance baseline, we randomly permute predicted latent vectors across trials and recompute the overlap.

Figure~\ref{exp4} reports Consistency@k across ROIs for neighborhood sizes $k\in\{5,20,35,50\}$, the dashed line indicates the random baseline. Across all $k$, both ridge regression and M$^2$A achieve values well above chance, indicating non-random local neighborhood consistency between neural observations and predicted latents. Moreover, M$^2$A yields consistently higher Consistency@k across most ROIs and neighborhood sizes, indicating stronger local neighborhood consistency in the predicted latent features compared to the ridge baseline. Overall, these results show that M$^2$A exhibits stronger local neighborhood consistency in latent space than the ridge baseline across a range of ROIs and neighborhood sizes.

\begin{table*}[t]
\centering
\caption{Representational consistency metrics across ROIs for the image latent feature $z$ and semantic conditioning representation $c$. RSA denotes Representational Similarity Analysis. We report RSA-Spearman correlation and distance-matrix correlations, including Pearson correlation ($r_P$) and Spearman correlation ($\rho_S$). Values are presented as \textbf{M$^2$A / Ridge}. Best results are in bold.}
\label{tab:rsa}
\renewcommand{\arraystretch}{1.2}
\begin{tabular}{l ccc ccc}
\toprule
& \multicolumn{3}{c}{image latent feature  ($z$)} & \multicolumn{3}{c}{semantic conditioning representation ($c$)} \\
\cmidrule(lr){2-4} \cmidrule(lr){5-7}
ROI & RSA-$\rho_S$ & Dist-$r_P$ & Dist-$\rho_S$ & RSA-$\rho_S$ & Dist-$r_P$ & Dist-$\rho_S$ \\
\midrule
early       & \textbf{0.409}/0.406 & \textbf{0.328}/0.261 & \textbf{0.279}/0.229 & 0.335/\textbf{0.347} & 0.268/\textbf{0.284} & 0.251/\textbf{0.270} \\
ventral     & \textbf{0.209}/0.195 & \textbf{0.145}/0.131 & \textbf{0.131}/0.130 & \textbf{0.498}/0.497 & \textbf{0.438}/0.424 & \textbf{0.408}/0.408 \\
midventral  & \textbf{0.177}/0.153 & \textbf{0.124}/0.122 & 0.102/\textbf{0.108} & \textbf{0.306}/0.276 & \textbf{0.247}/0.226 & \textbf{0.233}/0.215 \\
midlateral  & \textbf{0.143}/0.127 & \textbf{0.051}/0.040 & \textbf{0.041}/0.036 & \textbf{0.327}/0.296 & \textbf{0.268}/0.242 & \textbf{0.259}/0.238 \\
midparietal & \textbf{0.169}/0.149 & \textbf{0.124}/0.098 & \textbf{0.102}/0.091 & \textbf{0.329}/0.301 & \textbf{0.272}/0.250 & \textbf{0.254}/0.237 \\
lateral     & \textbf{0.165}/0.148 & \textbf{0.117}/0.103 & \textbf{0.114}/0.105 & 0.439/\textbf{0.448} & \textbf{0.391}/0.390 & 0.353/\textbf{0.367} \\
\bottomrule
\end{tabular}
\end{table*}

\begin{table}[t]
\centering
\caption{Jacobian diagnostics on subj01 (982 test and 300 training samples). Both regressors have full-column-rank Jacobians (rank 1024). $\sigma_{\min}$ denotes the range of smallest singular values; $\kappa_{\max}$ and Dist.\ ratio report upper and lower bounds on condition numbers and pairwise test-sample output-to-input distance ratios, respectively.}
\label{tab:jacobian}
\scriptsize
\setlength{\tabcolsep}{8pt}
\begin{tabular}{lcccc}
\toprule
Target &
$\sigma_{\min}$ (Test) &
$\sigma_{\min}$ (Train) &
$\kappa_{\max}$ &
Dist.\ ratio \\
\midrule
$z$ & 0.049--0.065 & 0.051--0.067 &
205 & 0.21 \\
$c$ & 0.071--0.089 & 0.076--0.090 &
339 & 0.54 \\
\bottomrule
\end{tabular}
\end{table}

To further examine whether the learned mapping preserves the broader pairwise geometry of the target feature space, we report Representational Similarity Analysis (RSA) using Spearman correlation and distance-matrix correlations for both the image latent feature  $z$ and the semantic conditioning representation $c$. RSA-Spearman evaluates whether the predicted and ground-truth features induce consistent representational dissimilarity structures, while distance-matrix correlations quantify how well pairwise distances in the predicted feature space correspond to those in the ground-truth feature space, using Pearson correlation for linear consistency and Spearman correlation for rank-order consistency.

Table~\ref{tab:rsa} summarizes the results across ROIs. For the image latent feature  $z$, M$^2$A outperforms ridge regression across almost all ROIs and metrics, demonstrating stronger preservation of the pairwise geometry in the latent space. For the semantic conditioning representation $c$, M$^2$A also shows clear advantages in most higher-level and intermediate ROIs, particularly in the midventral, midlateral, and midparietal regions, where it improves all three structure-preservation metrics over ridge. Although ridge performs slightly better in several cases, such as the early ROI and selected lateral metrics for $c$, the trend indicates that M$^2$A provides more reliable preservation of representational relationships. Overall, these results complement the Consistency@$k$ analysis by showing that M$^2$A not only improves local neighborhood preservation, but also more effectively maintains the broader representational geometry of the decoded feature space.

\begin{table*}[t]
\centering
\caption{{ROI-wise comparison of prediction performance for semantic conditioning representation $c$ and image latent feature $z$. We compare \textit{Takagi and Nishimoto (2023)} \cite{takagi2023high}, ridge regression, and \textbf{M$^2$A} (ours) using Pearson correlation ($r$), cosine similarity (Cos), and Pairwise Similarity Metric (PSM) accuracy evaluated using the two-alternative forced-choice protocol. For all three methods, we report the mean and standard deviation across Subjects 01, 02, and 05. Best results are highlighted in \textbf{bold}.}}
\label{tab:roi-metrics-takagi-ridge-mlp}
\resizebox{\textwidth}{!}{%
\begin{tabular}{cc*{3}{ccc}}
\toprule
\multirow{2}{*}{\centering\textbf{Target}} & \multirow{2}{*}{\centering\textbf{Metric}}
& \multicolumn{3}{c}{\textbf{ventral}} & \multicolumn{3}{c}{\textbf{early}} & \multicolumn{3}{c}{\textbf{midventral}} \\
\cmidrule(lr){3-5}\cmidrule(lr){6-8}\cmidrule(lr){9-11}
& & \textit{Takagi} & \textit{Ridge} & \textit{M$^2$A} & \textit{Takagi} & \textit{Ridge} & \textit{M$^2$A} & \textit{Takagi} & \textit{Ridge} & \textit{M$^2$A} \\
\midrule
\multirow{3}{*}{\textbf{c}} & $r$ & $0.314\pm0.024$ & $0.725\pm0.007$ & $\mathbf{0.746\pm0.005}$ & $0.234\pm0.026$ & $\mathbf{0.687\pm0.008}$ & $0.687\pm0.013$ & $0.269\pm0.054$ & $0.684\pm0.022$ & $\mathbf{0.696\pm0.028}$ \\
& Cos & $0.311\pm0.024$ & $0.731\pm0.006$ & $\mathbf{0.751\pm0.005}$ & $0.232\pm0.025$ & $\mathbf{0.693\pm0.008}$ & $0.693\pm0.013$ & $0.267\pm0.053$ & $0.690\pm0.021$ & $\mathbf{0.702\pm0.027}$ \\
& PSM & $0.990\pm0.003$ & $0.993\pm0.002$ & $\mathbf{0.994\pm0.001}$ & $0.958\pm0.017$ & $\mathbf{0.962\pm0.014}$ & $0.960\pm0.016$ & $0.961\pm0.025$ & $0.955\pm0.029$ & $\mathbf{0.962\pm0.025}$ \\
\midrule
\multirow{3}{*}{\textbf{z}} & $r$ & $0.105\pm0.011$ & $\mathbf{0.205\pm0.003}$ & $0.177\pm0.008$ & $0.210\pm0.031$ & $\mathbf{0.292\pm0.033}$ & $0.263\pm0.036$ & $0.148\pm0.019$ & $\mathbf{0.192\pm0.022}$ & $0.183\pm0.018$ \\
& Cos & $0.109\pm0.013$ & $\mathbf{0.213\pm0.004}$ & $0.185\pm0.009$ & $0.214\pm0.030$ & $\mathbf{0.298\pm0.033}$ & $0.271\pm0.036$ & $0.152\pm0.021$ & $\mathbf{0.201\pm0.022}$ & $0.190\pm0.019$ \\
& PSM & $0.818\pm0.021$ & $0.849\pm0.007$ & $\mathbf{0.851\pm0.008}$ & $\mathbf{0.957\pm0.027}$ & $0.953\pm0.026$ & $0.956\pm0.029$ & $\mathbf{0.853\pm0.028}$ & $0.832\pm0.032$ & $0.850\pm0.026$ \\
\bottomrule
\end{tabular}%
}

\vspace{1em}

\resizebox{\textwidth}{!}{%
\begin{tabular}{cc*{3}{ccc}}
\toprule
\multirow{2}{*}{\centering\textbf{Target}} & \multirow{2}{*}{\centering\textbf{Metric}}
& \multicolumn{3}{c}{\textbf{midlateral}} & \multicolumn{3}{c}{\textbf{midparietal}} & \multicolumn{3}{c}{\textbf{lateral}} \\
\cmidrule(lr){3-5}\cmidrule(lr){6-8}\cmidrule(lr){9-11}
& & \textit{Takagi} & \textit{Ridge} & \textit{M$^2$A} & \textit{Takagi} & \textit{Ridge} & \textit{M$^2$A} & \textit{Takagi} & \textit{Ridge} & \textit{M$^2$A} \\
\midrule
\multirow{3}{*}{\textbf{c}} & $r$ & $0.279\pm0.030$ & $0.686\pm0.013$ & $\mathbf{0.700\pm0.021}$ & $0.279\pm0.027$ & $0.685\pm0.010$ & $\mathbf{0.699\pm0.016}$ & $0.314\pm0.021$ & $0.727\pm0.007$ & $\mathbf{0.737\pm0.009}$ \\
& Cos & $0.276\pm0.030$ & $0.692\pm0.012$ & $\mathbf{0.706\pm0.020}$ & $0.276\pm0.027$ & $0.691\pm0.009$ & $\mathbf{0.705\pm0.015}$ & $0.312\pm0.021$ & $0.732\pm0.007$ & $\mathbf{0.742\pm0.009}$ \\
& PSM & $0.970\pm0.014$ & $0.965\pm0.013$ & $\mathbf{0.970\pm0.013}$ & $0.971\pm0.013$ & $0.967\pm0.013$ & $\mathbf{0.972\pm0.012}$ & $0.990\pm0.002$ & $0.992\pm0.002$ & $\mathbf{0.992\pm0.001}$ \\
\midrule
\multirow{3}{*}{\textbf{z}} & $r$ & $0.127\pm0.008$ & $\mathbf{0.175\pm0.004}$ & $0.166\pm0.006$ & $0.141\pm0.005$ & $\mathbf{0.184\pm0.007}$ & $0.173\pm0.005$ & $0.077\pm0.005$ & $\mathbf{0.184\pm0.003}$ & $0.156\pm0.003$ \\
& Cos & $0.129\pm0.008$ & $\mathbf{0.182\pm0.005}$ & $0.173\pm0.006$ & $0.142\pm0.005$ & $\mathbf{0.191\pm0.006}$ & $0.179\pm0.005$ & $0.079\pm0.005$ & $\mathbf{0.192\pm0.003}$ & $0.164\pm0.004$ \\
& PSM & $\mathbf{0.817\pm0.001}$ & $0.793\pm0.006$ & $0.815\pm0.009$ & $\mathbf{0.835\pm0.006}$ & $0.813\pm0.005$ & $0.825\pm0.008$ & $0.750\pm0.011$ & $0.806\pm0.007$ & $\mathbf{0.807\pm0.004}$ \\
\bottomrule
\end{tabular}%
}
\end{table*}

\begin{table}[t]
\centering
\caption{Effect of neural-side Principal Component Analysis dimension ($d$) on M$^2$A prediction performance for the image latent feature $z$ and semantic conditioning representation $c$. The metrics include Pearson correlation (r), cosine similarity (Cos), and Pairwise Similarity Metric (PSM). Best in each column is in \textbf{bold}.}
\resizebox{0.9\columnwidth}{!}{
\begin{tabular}{c|cc|cc|cc}
\toprule
\multirow{2}{*}{$d$} & \multicolumn{2}{c|}{r} & \multicolumn{2}{c|}{Cos} & \multicolumn{2}{c}{PSM} \\
 & $z$ & $c$ & $z$ & $c$ & $z$ & $c$ \\
\midrule
  64   & 0.209 & 0.720 & 0.220 & 0.725 & 0.894 & 0.982 \\
 128   & 0.246 & 0.740 & 0.258 & 0.745 & 0.943 & 0.990 \\
 256   & 0.285 & 0.750 & 0.292 & 0.754 & 0.972 & 0.993 \\
 512   & 0.297 & \textbf{0.753} & 0.304 & \textbf{0.757} & 0.979 & \textbf{0.994} \\
\textbf{1024} & \textbf{0.301} & 0.745 & \textbf{0.309} & 0.749 & \textbf{0.984} & \textbf{0.994} \\
 2048  & 0.298 & 0.740 & 0.305 & 0.745 & \textbf{0.984} & 0.993 \\
\bottomrule
\end{tabular}}

\label{tab:pca_singlecol_best}
\end{table}

\begin{table}[t]
\centering
\caption{Comparison of linear and nonlinear dimensionality reduction for latent prediction on subj01. The metrics include Pearson correlation (r), cosine similarity (Cos), and Pairwise Similarity Metric (PSM). Best results are highlighted in \textbf{bold}.}
\label{tab:pca_kpca_ablation}
\small
\begin{tabular*}{0.9\columnwidth}{@{\extracolsep{\fill}}lcc|cc@{}}
\toprule
Metric & PCA-$c$ & KPCA-$c$ & PCA-$z$ & KPCA-$z$ \\
\midrule
$r$ & \textbf{0.745} & 0.730 & 0.301 & \textbf{0.313} \\
Cos      & \textbf{0.749} & 0.735 & 0.309 & \textbf{0.319} \\
PSM         & \textbf{0.994} & 0.993 & \textbf{0.984} & 0.977 \\
\bottomrule
\end{tabular*}
\end{table}

To further examine the local differential properties of the learned correspondence, we analyze the Jacobians of the trained regressors for the image latent feature $z$ and semantic conditioning
representation $c$. The Jacobians are evaluated in the 2048-dimensional output PCA coordinates. As shown in Table~\ref{tab:jacobian}, both regressors exhibit full-column-rank Jacobians at all evaluated training and test samples, with positive smallest singular values and bounded condition numbers. The pairwise distance ratios further indicate separation of distinct test representations. These results provide empirical evidence of local non-degeneracy in the learned mappings, complementing the neighborhood and representational consistency analyses.

\subsection{Quantitative Evaluation of Cross-Manifold Alignment}

To evaluate ROI-wise decoding performance for the semantic conditioning representation $c$ and image latent feature  $z$, we compare three different regression methods: our M$^2$A with PCA-based MLP regression, Ridge Regression and the method of \cite{takagi2023high}. Ridge regression serves as a direct voxel-to-latent linear baseline, providing a reference for evaluating the proposed PCA-based nonlinear mapping. The method of \cite{takagi2023high} serves as a representative brain-to-image reconstruction approach that employs Stable Diffusion to reconstruct visual stimuli from fMRI signals. Its results are obtained through our reproduction using the officially released code. Performance is reported across multiple ROIs using three complementary metrics: Pearson correlation, cosine similarity, and Pairwise Similarity Metric evaluated using Two-Alternative Forced Choice (PSM-2AFC) accuracy. For all three methods, we report the mean and sample SD across Subjects 01, 02, and 05.

As shown in Table~\ref{tab:roi-metrics-takagi-ridge-mlp}, for the semantic conditioning representation $c$, M$^2$A achieves favorable performance across most ROIs. For Pearson correlation and cosine similarity, M$^2$A outperforms ridge regression in five of the six ROIs and achieves comparable results in the early ROI. The highest correlation-based scores are obtained in the ventral ROI, with a mean Pearson correlation of $0.746\pm0.005$ and cosine similarity of $0.751\pm0.005$. In contrast, the method of \cite{takagi2023high} yields lower correlation values across the ROIs, while M$^2$A achieves higher PSM accuracy than ridge regression in most ROIs. For the image latent feature $z$, absolute correlations remain lower across methods, with the early visual ROI providing the strongest prediction performance. While ridge regression performs better in Pearson correlation and cosine similarity, M$^2$A demonstrates an advantage in mean PSM accuracy across all six ROIs. In the early visual ROI, the three evaluated methods achieve closely comparable PSM accuracy, further highlighting the differences in performance across evaluation metrics. The means and standard deviations suggest that the ROI-specific trends are broadly stable across the subjects.

Overall, these results demonstrate that modeling intermediate latent representations can improve neural-to-image decoding performance across multiple ROIs and evaluation metrics. Our theoretical framework provides an interpretable perspective for understanding these empirical improvements.

\begin{figure*}[t]
    \centering
    \includegraphics[width=0.9\linewidth]{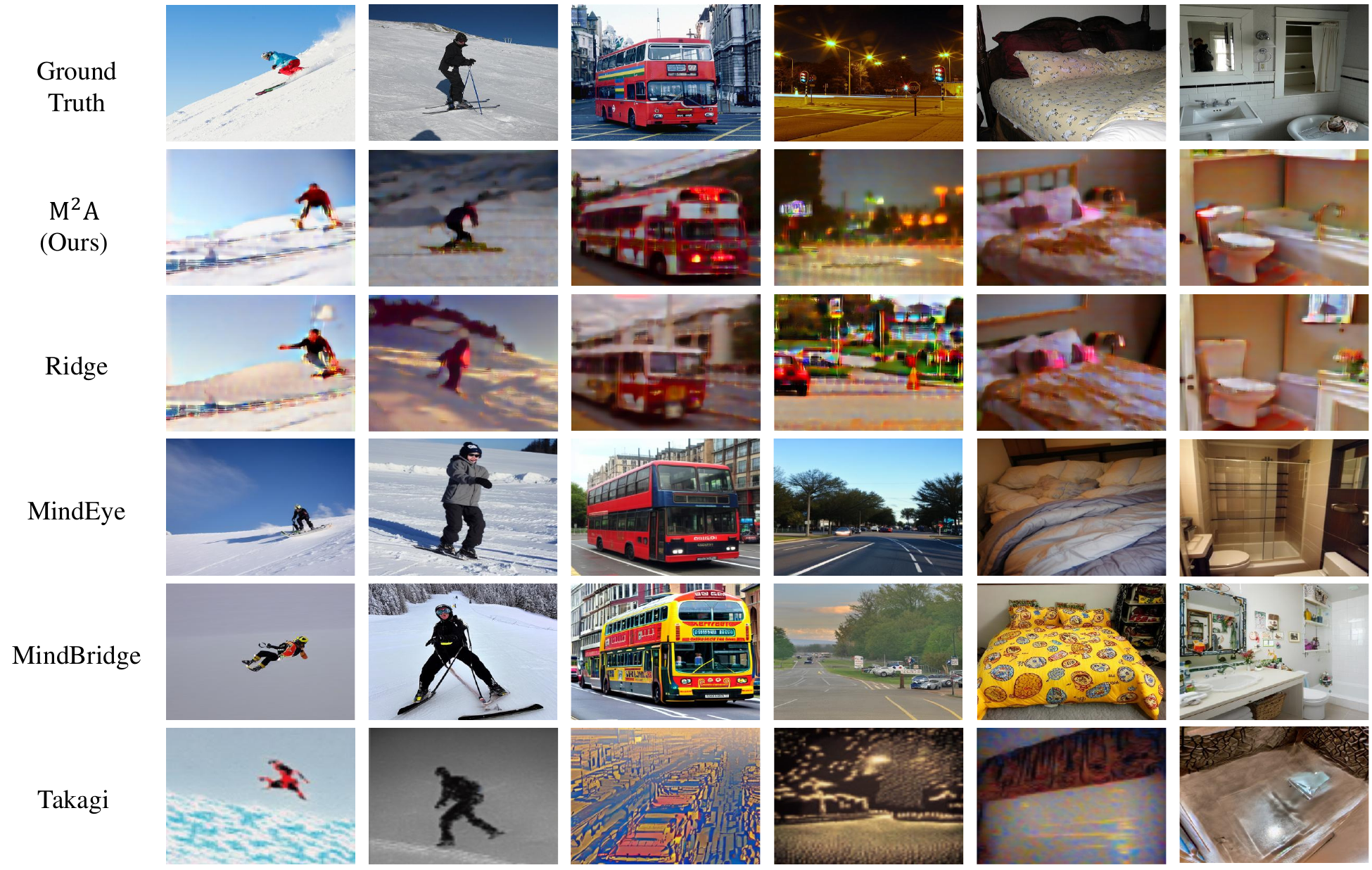}
    \caption{Qualitative comparison of image reconstruction results using M$^2$A, ridge regression, MindEye, MindBridge, and the method of Takagi.}
    \label{fig:exp1}
\end{figure*}

\subsection{Effect of Neural-Side Representation and Dimensionality}

Table~\ref{tab:pca_singlecol_best} shows the effect of the PCA dimensionality used on the neural side on the performance of M$^2$A.

As the dimensionality increases from 64 to 512--1024, performance improves consistently across all metrics for both the semantic conditioning representation $c$ and the structural component $z$, indicating that overly aggressive dimensionality reduction discards information relevant for neural-to-latent prediction. Performance improves steadily as the neural-side PCA dimension increases up to 512--1024, after which gains saturate or slightly decline. This suggests that incorporating additional components beyond this range provides limited benefit and may introduce redundant or noisy directions. Overall, the results indicate that M$^2$A is sensitive to neural-side dimensionality, with an intermediate dimensional regime offering the best trade-off between expressivity and stability.

To further examine the effect of linear and nonlinear dimensionality reduction on latent prediction, we compare PCA with Kernel Principal Component Analysis (KPCA), using MLP regressors for both methods. The comparison is conducted on the ventral ROI for
semantic conditioning representation $c$ and the early visual ROI for image latent feature $z$. As shown in Table~\ref{tab:pca_kpca_ablation}, PCA achieves higher Pearson correlation, cosine similarity, and PSM-2AFC accuracy for $c$. For $z$, KPCA achieves slightly higher Pearson correlation and cosine similarity, whereas PCA obtains higher PSM-2AFC accuracy. This difference may reflect more pronounced nonlinear relationships in the neural representations relevant to image latent prediction, which can benefit from nonlinear dimensionality reduction. Nevertheless, PCA achieves competitive performance across both prediction targets, supporting its use as a practical and effective approach for low-dimensional neural representation estimation.

\subsection{Visual Comparison Across Reconstruction Methods}

Figure~\ref{fig:exp1} presents a qualitative comparison of reconstructed images obtained using M$^2$A, ridge regression, MindEye \cite{scotti2023reconstructing}, MindBridge \cite{mindbridge2024}, and the method of \cite{takagi2023high}. For MindEye and MindBridge, we use their officially released pretrained models, and the method of \cite{takagi2023high} is reproduced through retraining. The results show that M$^2$A appears to retain certain salient scene attributes more faithfully, particularly the characteristic appearance of the red double-decker bus and the subdued illumination of the nighttime street. Although MindEye and MindBridge often generate sharper images with richer visual details, their reconstructions sometimes exhibit discrepancies in scene composition, object appearance, or lighting conditions relative to the ground truth. In comparison, M$^2$A shows favorable correspondence with the original scenes in these aspects. The results of \cite{takagi2023high} exhibit more pronounced discrepancies in scene structure and object appearance across several examples.  Overall, these qualitative observations are consistent with the quantitative results reported earlier. In particular, they align with the view that modeling a structured correspondence between neural representations and generative latents can support improved semantic consistency in reconstruction.

\begin{figure*}[ht]
    \centering
    \includegraphics[width=\linewidth]{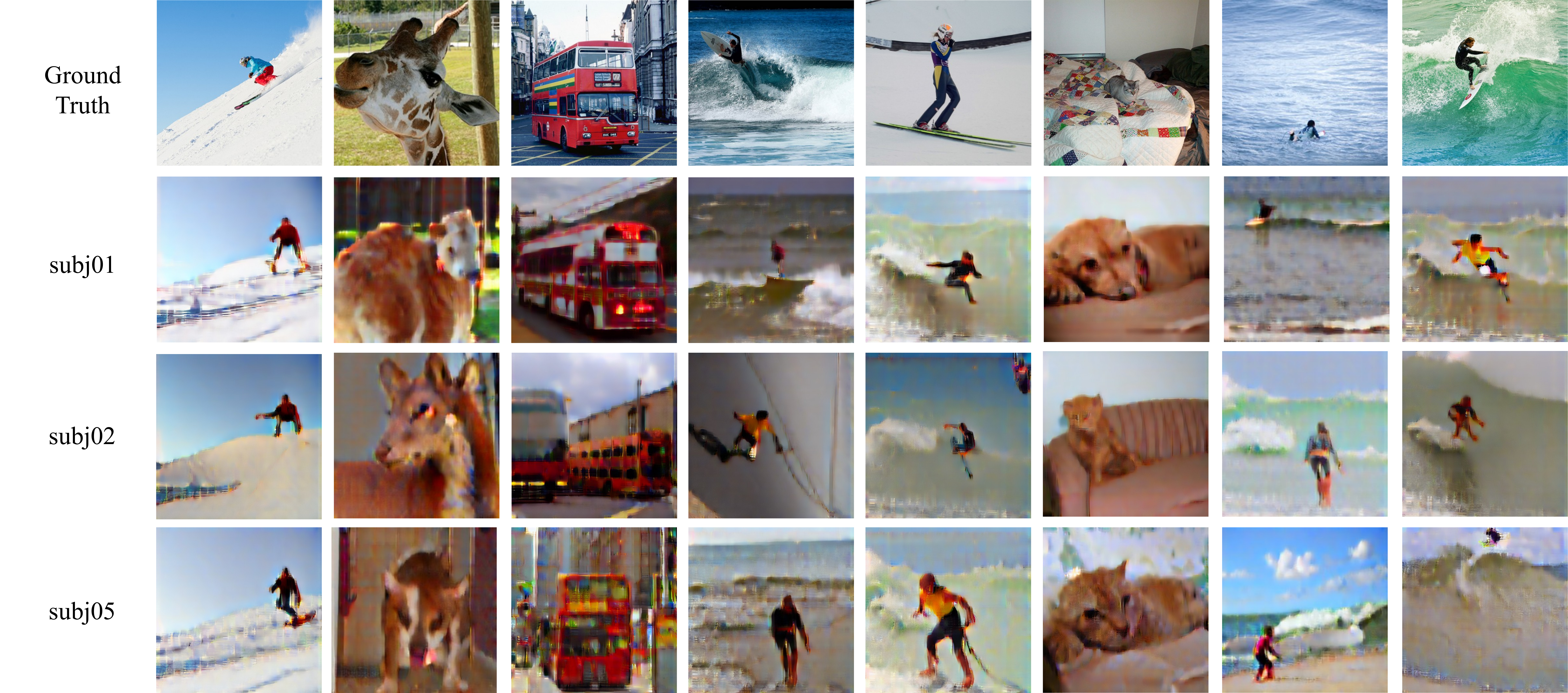}
    \caption{Multi-subject generalization of image reconstruction. The first row shows the ground-truth images, while the remaining rows present reconstructions for subj01, subj02, and subj05.}
    \label{cross}
\end{figure*}

\subsection{Multi-Subject Evaluation}

To examine whether the proposed framework generalizes beyond a single individual, we conduct a multi-subject evaluation on subj02 and subj05. For all subjects, models are trained and evaluated following the same protocol, with identical architectural choices and hyperparameters.

As shown in Figure \ref{cross}, despite inter-subject variability in fMRI responses, M$^2$A produces reconstructions that remain semantically coherent across subjects. In particular, high-level scene and object categories are consistently reflected in the reconstructed images, even when low-level details vary across individuals. These results suggest that the proposed framework can be applied consistently across subjects under the same modeling assumptions, without requiring subject-specific architectural changes.

\begin{figure}[t]
    \centering
    \includegraphics[width=0.8\linewidth]{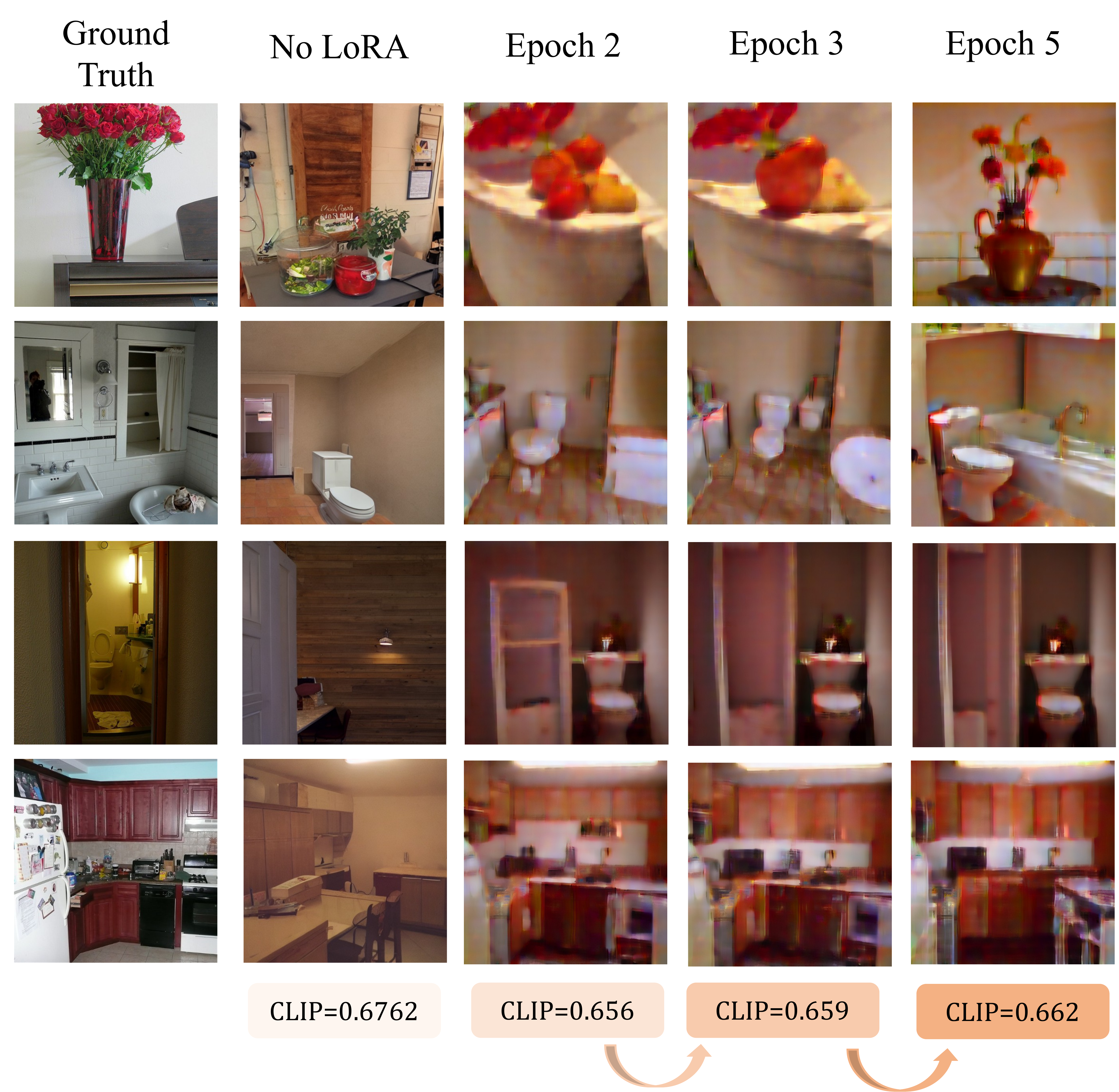}
    \caption{Visual comparison across LoRA fine-tuning epochs with the corresponding CLIP similarity scores.}
    \label{fig:lora-epoch}
\end{figure}

\begin{figure}[htbp]
\centering
\includegraphics[width=\linewidth]{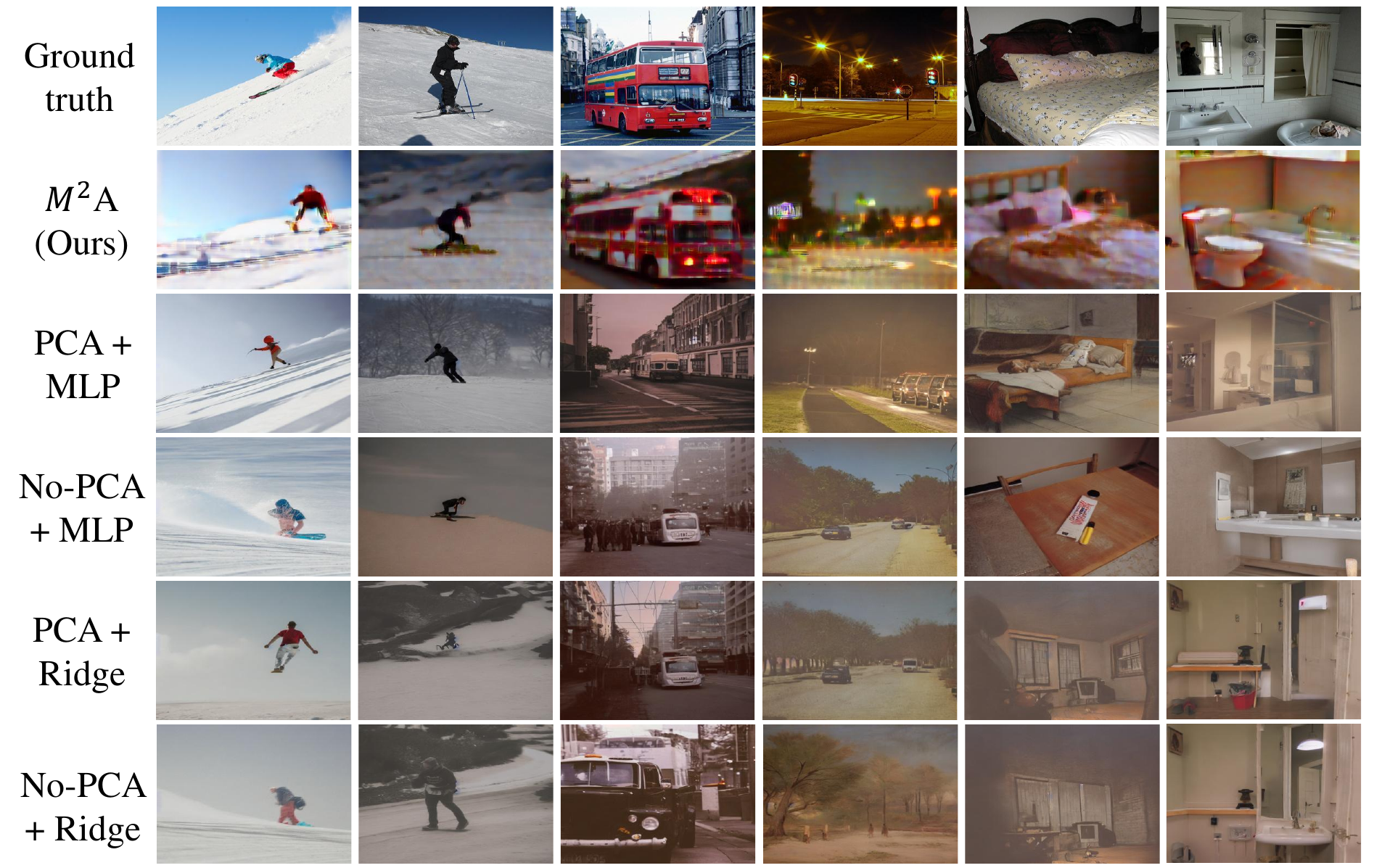}
\caption{Qualitative component ablation on Subject 01. The complete M$^2$A uses PCA, MLP, and LoRA, while the four remaining variants compare PCA and regression choices without LoRA adaptation.}
\label{fig:component_ablation}
\end{figure}

\subsection{Component Ablation Study}
\label{Lora}

Figure~\ref{fig:lora-epoch} illustrates reconstructed images produced by M$^2$A at different stages of LoRA fine-tuning, together with the average CLIP similarity computed over the test set at each epoch. Reconstructions obtained without LoRA fine-tuning exhibit noticeable semantic and structural mismatches with the ground-truth images, despite achieving relatively high CLIP similarity.
In contrast, reconstructions from later fine-tuning stages appear more semantically coherent and spatially stable.

As fine-tuning progresses, CLIP similarity increases monotonically, indicating improved alignment under this proxy metric.
Qualitatively, reconstructions across epochs 2, 3, and 5 show broadly similar global structure, while later epochs tend to yield more consistent spatial organization and clearer visual details.
These observations suggest that LoRA enables the pretrained generator to better accommodate the distribution of neural-predicted latent codes, without altering the generator architecture or retraining it from scratch.

To further investigate the contributions of PCA and the regression architecture, we conduct an additional component ablation, as illustrated in Fig.~\ref{fig:component_ablation}. Specifically, four configurations are evaluated: PCA + MLP, No-PCA + MLP, PCA + Ridge, and No-PCA + Ridge, all without LoRA adaptation. For a controlled comparison, all four variants use the same Stable Diffusion v1.4 latent extraction pipeline, pretrained generator,
and DDIM sampling settings. By comparing these configurations, we examine the influence of neural-side dimensionality reduction and regression architecture. The results show that PCA-based representation estimation and nonlinear regression facilitate the recovery of salient scene characteristics, particularly in preserving scene environments and object-related information in several examples. Compared with these variants, the complete M$^2$A exhibits favorable correspondence with the ground-truth images in characteristic object appearance and scene illumination. Together with the preceding LoRA ablation, these results demonstrate the complementary contributions of representation estimation, nonlinear correspondence learning, and generator adaptation to the reconstruction process.

\section{Discussion}

\subsection{Connections to Prior Methods}
The proposed framework provides a unified mathematical perspective for understanding the structured correspondence underlying different brain-to-image decoding paradigms. Although existing approaches vary in their architectures and reconstruction strategies, they generally involve inferring visual information from neural observations, establishing correspondences between representation spaces, and recovering images through reconstruction or generation. These functional stages can be interpreted through the representational spaces and composite mapping structure introduced in this article.

In early encoding-based and Bayesian reconstruction approaches, neural encoding models characterize the relationship between visual information and observed brain responses, corresponding conceptually to the observation process described by $\phi$ in our framework \cite{naselaris2009bayesian}. The subsequent inference process can be understood in relation to the latent representation estimation. Similarly, deep feature-based decoding approaches map brain activity into hierarchical visual features and subsequently reconstruct images from the predicted features \cite{shen2019deep}. Such feature mappings can be interpreted as establishing correspondences between latent visual representations and downstream visual representations, followed by image reconstruction. More direct neural-to-image architectures can be interpreted as combining several of these functional stages within a single computational mapping \cite{beliy2019voxels}.

For generative-model-based approaches, neural observations are mapped to latent features, semantic conditioning representations, or other visual representations that guide the generative process \cite{st2018generative, scotti2023reconstructing, ozcelik2023natural, lu2023minddiffuser}. These representations can be understood as the latent generative representation space in our framework, with their specific forms determined by the underlying generative model. The  feature mapping procedures establish correspondences between latent visual representations and generative latents, while the generators reconstruct visual stimuli from the predicted representations. Methods incorporating both semantic and structural information further illustrate how multiple representation mappings can be combined within the decoding process.

Taken together, these decoding paradigms illustrate how different computational architectures can be understood through a common structure of correspondence among neural observations, latent visual representations, and generative representations. By explicitly characterizing these representation spaces and their mapping relationships, the proposed framework offers a unified geometric perspective for interpreting different brain-to-image reconstruction strategies and understanding the structural organization underlying their decoding processes.

\subsection{Limitation and Future Work}

While this work formulates brain-to-image reconstruction through the relationships among neural signals, latent visual representations, and generative latent spaces, its empirical validation primarily relies on fMRI, which offers high spatial resolution but limited temporal precision. Future work may extend the proposed framework to other neural recording modalities, including MEG, EEG, and intracranial recordings. Furthermore, our quantitative metrics assess latent prediction accuracy, representational consistency, and semantic similarity, but may not fully reflect reconstruction quality as perceived by human observers. Future work may incorporate systematic human perceptual evaluations alongside existing quantitative and qualitative analyses to provide a more comprehensive assessment of reconstruction fidelity and visual quality. Another promising direction is cross-subject generalization, as the current implementation relies on subject-specific fMRI training data. Future work may investigate shared latent visual representations, subject-invariant representation learning, and cross-subject alignment mechanisms to reduce subject-specific data requirements and facilitate few-shot and zero-shot brain-to-image reconstruction across individuals.

\section{Conclusion}

This work introduces a theoretically grounded and computationally tractable framework that formulates brain-to-image reconstruction as a structured correspondence between representation spaces. By modeling the brain observed manifold, latent visual manifold, and latent generative manifold, we provide a unified mathematical framework on neural decoding that makes the underlying structural assumptions explicit. Within this formulation, regression-based decoding can be interpreted as a composite mapping that is locally well-behaved under standard smoothness and non-degeneracy conditions, providing insight into when stable correspondence between neural signals and generative representations can be expected. We further implement our framework as the Manifold-Aligned Mapper (M$^2$A), which combines representation decomposition, regression, and lightweight generator adaptation. Overall, this work provides a principled framework for analyzing brain-to-image decoding as a structured correspondence between representation spaces.

\bibliographystyle{IEEEtran}
\bibliography{references}

@article{naselaris2009bayesian,
  title={Bayesian reconstruction of natural images from human brain activity},
  author={Naselaris, Thomas and Prenger, Ryan J and Kay, Kendrick N and Oliver, Michael and Gallant, Jack L},
  journal={Neuron},
  volume={63},
  number={6},
  pages={902--915},
  year={2009},
  publisher={Elsevier}
}

@article{kay2008identifying,
  title={Identifying natural images from human brain activity},
  author={Kay, Kendrick N and Naselaris, Thomas and Prenger, Ryan J and Gallant, Jack L},
  journal={Nature},
  volume={452},
  number={7185},
  pages={352--355},
  year={2008},
  publisher={Nature Publishing Group UK London}
}

@article{beliy2019voxels,
  title={From voxels to pixels and back: Self-supervision in natural-image reconstruction from fMRI},
  author={Beliy, Roman and Gaziv, Guy and Hoogi, Assaf and Strappini, Francesca and Golan, Tal and Irani, Michal},
  journal={Advances in Neural Information Processing Systems},
  volume={32},
  year={2019}
}

@article{scotti2023reconstructing,
  title={Reconstructing the mind's eye: fmri-to-image with contrastive learning and diffusion priors},
  author={Scotti, Paul and Banerjee, Atmadeep and Goode, Jimmie and Shabalin, Stepan and Nguyen, Alex and Dempster, Aidan and Verlinde, Nathalie and Yundler, Elad and Weisberg, David and Norman, Kenneth and others},
  journal={Advances in Neural Information Processing Systems},
  volume={36},
  pages={24705--24728},
  year={2023}
}

@inproceedings{takagi2023high,
  title={High-resolution image reconstruction with latent diffusion models from human brain activity},
  author={Takagi, Yu and Nishimoto, Shinji},
  booktitle={Proceedings of the IEEE/CVF conference on computer vision and pattern recognition},
  pages={14453--14463},
  year={2023}
}

@article{ozcelik2023natural,
  title={Natural scene reconstruction from fMRI signals using generative latent diffusion},
  author={Ozcelik, Furkan and VanRullen, Rufin},
  journal={Scientific Reports},
  volume={13},
  number={1},
  pages={15666},
  year={2023},
  publisher={Nature Publishing Group UK London}
}

@inproceedings{lu2023minddiffuser,
  title={Minddiffuser: Controlled image reconstruction from human brain activity with semantic and structural diffusion},
  author={Lu, Yizhuo and Du, Changde and Zhou, Qiongyi and Wang, Dianpeng and He, Huiguang},
  booktitle={Proceedings of the 31st ACM international conference on multimedia},
  pages={5899--5908},
  year={2023}
}

@inproceedings{guo2024mindldm,
  title={Mindldm: Reconstruct visual stimuli from fmri using latent diffusion model},
  author={Guo, Junhao and Yi, Chanlin and Li, Fali and Xu, Peng and Tian, Yin},
  booktitle={2024 IEEE International Conference on Computational Intelligence and Virtual Environments for Measurement Systems and Applications (CIVEMSA)},
  pages={1--6},
  year={2024},
  organization={IEEE}
}

@article{lan2023seeing,
  title={Seeing through the brain: image reconstruction of visual perception from human brain signals},
  author={Lan, Yu-Ting and Ren, Kan and Wang, Yansen and Zheng, Wei-Long and Li, Dongsheng and Lu, Bao-Liang and Qiu, Lili},
  journal={arXiv preprint arXiv:2308.02510},
  year={2023}
}

@article{mai2023unibrain,
  title={Unibrain: Unify image reconstruction and captioning all in one diffusion model from human brain activity},
  author={Mai, Weijian and Zhang, Zhijun},
  journal={arXiv preprint arXiv:2308.07428},
  year={2023}
}

@article{shen2019deep,
  title={Deep image reconstruction from human brain activity},
  author={Shen, Guohua and Horikawa, Tomoyasu and Majima, Kei and Kamitani, Yukiyasu},
  journal={PLoS computational biology},
  volume={15},
  number={1},
  pages={e1006633},
  year={2019},
  publisher={Public Library of Science San Francisco, CA USA}
}

@article{zheng2020decoding,
  title={Decoding human brain activity with deep learning},
  author={Zheng, Xiao and Chen, Wanzhong and Li, Mingyang and Zhang, Tao and You, Yang and Jiang, Yun},
  journal={Biomedical Signal Processing and Control},
  volume={56},
  pages={101730},
  year={2020},
  publisher={Elsevier}
}

@article{dicarlo2007untangling,
  title={Untangling invariant object recognition},
  author={DiCarlo, James J and Cox, David D},
  journal={Trends in cognitive sciences},
  volume={11},
  number={8},
  pages={333--341},
  year={2007},
  publisher={Elsevier}
}

@article{kriegeskorte2013representational,
  title={Representational geometry: integrating cognition, computation, and the brain},
  author={Kriegeskorte, Nikolaus and Kievit, Rogier A},
  journal={Trends in cognitive sciences},
  volume={17},
  number={8},
  pages={401--412},
  year={2013},
  publisher={Elsevier}
}

@article{chang2017code,
  title={The code for facial identity in the primate brain},
  author={Chang, Le and Tsao, Doris Y},
  journal={Cell},
  volume={169},
  number={6},
  pages={1013--1028},
  year={2017},
  publisher={Elsevier}
}

@article{kriegeskorte2008representational,
  title={Representational similarity analysis-connecting the branches of systems neuroscience},
  author={Kriegeskorte, Nikolaus and Mur, Marieke and Bandettini, Peter A},
  journal={Frontiers in systems neuroscience},
  volume={2},
  pages={249},
  year={2008},
  publisher={Frontiers}
}

@inproceedings{upadhyay2019robust,
  title={Robust super-resolution GAN, with manifold-based and perception loss},
  author={Upadhyay, Uddeshya and Awate, Suyash P},
  booktitle={2019 IEEE 16th International Symposium on Biomedical Imaging (ISBI 2019)},
  pages={1372--1376},
  year={2019},
  organization={IEEE}
}

@inproceedings{pan2023drag,
  title={Drag your gan: Interactive point-based manipulation on the generative image manifold},
  author={Pan, Xingang and Tewari, Ayush and Leimk{\"u}hler, Thomas and Liu, Lingjie and Meka, Abhimitra and Theobalt, Christian},
  booktitle={ACM SIGGRAPH 2023 conference proceedings},
  pages={1--11},
  year={2023}
}

@article{zheng2022learning,
  title={Learning manifold dimensions with conditional variational autoencoders},
  author={Zheng, Yijia and He, Tong and Qiu, Yixuan and Wipf, David P},
  journal={Advances in Neural Information Processing Systems},
  volume={35},
  pages={34709--34721},
  year={2022}
}

@inproceedings{miolane2020learning,
  title={Learning weighted submanifolds with variational autoencoders and riemannian variational autoencoders},
  author={Miolane, Nina and Holmes, Susan},
  booktitle={Proceedings of the IEEE/CVF conference on computer vision and pattern recognition},
  pages={14503--14511},
  year={2020}
}

@article{he2023manifold,
  title={Manifold preserving guided diffusion},
  author={He, Yutong and Murata, Naoki and Lai, Chieh-Hsin and Takida, Yuhta and Uesaka, Toshimitsu and Kim, Dongjun and Liao, Wei-Hsiang and Mitsufuji, Yuki and Kolter, J Zico and Salakhutdinov, Ruslan and others},
  journal={arXiv preprint arXiv:2311.16424},
  year={2023}
}

@inproceedings{li2024spd,
  title={Spd-ddpm: Denoising diffusion probabilistic models in the symmetric positive definite space},
  author={Li, Yunchen and Yu, Zhou and He, Gaoqi and Shen, Yunhang and Li, Ke and Sun, Xing and Lin, Shaohui},
  booktitle={Proceedings of the AAAI conference on artificial intelligence},
  volume={38},
  number={12},
  pages={13709--13717},
  year={2024}
}

@article{loaiza2024deep,
  title={Deep generative models through the lens of the manifold hypothesis: A survey and new connections},
  author={Loaiza-Ganem, Gabriel and Ross, Brendan Leigh and Hosseinzadeh, Rasa and Caterini, Anthony L and Cresswell, Jesse C},
  journal={arXiv preprint arXiv:2404.02954},
  year={2024}
}

@article{pidstrigach2022score,
  title={Score-based generative models detect manifolds},
  author={Pidstrigach, Jakiw},
  journal={Advances in Neural Information Processing Systems},
  volume={35},
  pages={35852--35865},
  year={2022}
}

@article{ventura2024manifolds,
  title={Manifolds, random matrices and spectral gaps: The geometric phases of generative diffusion},
  author={Ventura, Enrico and Achilli, Beatrice and Silvestri, Gianluigi and Lucibello, Carlo and Ambrogioni, Luca},
  journal={arXiv preprint arXiv:2410.05898},
  year={2024}
}

@article{fujiwara2009estimating,
  title={Estimating image bases for visual image reconstruction from human brain activity},
  author={Fujiwara, Yusuke and Miyawaki, Yoichi and Kamitani, Yukiyasu},
  journal={Advances in neural information processing systems},
  volume={22},
  year={2009}
}

@article{schoenmakers2013linear,
  title={Linear reconstruction of perceived images from human brain activity},
  author={Schoenmakers, Sanne and Barth, Markus and Heskes, Tom and Van Gerven, Marcel},
  journal={NeuroImage},
  volume={83},
  pages={951--961},
  year={2013},
  publisher={Elsevier}
}

@article{shen2019end,
  title={End-to-end deep image reconstruction from human brain activity},
  author={Shen, Guohua and Dwivedi, Kshitij and Majima, Kei and Horikawa, Tomoyasu and Kamitani, Yukiyasu},
  journal={Frontiers in computational neuroscience},
  volume={13},
  pages={21},
  year={2019},
  publisher={Frontiers Media SA}
}

@article{mai2024brain,
  title={Brain-conditional multimodal synthesis: A survey and taxonomy},
  author={Mai, Weijian and Zhang, Jian and Fang, Pengfei and Zhang, Zhijun},
  journal={IEEE Transactions on Artificial Intelligence},
  year={2024},
  publisher={IEEE}
}

@inproceedings{st2018generative,
  title={Generative adversarial networks conditioned on brain activity reconstruct seen images},
  author={St-Yves, Ghislain and Naselaris, Thomas},
  booktitle={2018 IEEE international conference on systems, man, and cybernetics (SMC)},
  pages={1054--1061},
  year={2018},
  organization={IEEE}
}

@article{lin2022mind,
  title={Mind reader: Reconstructing complex images from brain activities},
  author={Lin, Sikun and Sprague, Thomas and Singh, Ambuj K},
  journal={Advances in Neural Information Processing Systems},
  volume={35},
  pages={29624--29636},
  year={2022}
}

@article{koide2023mental,
  title={Mental image reconstruction from human brain activity},
  author={Koide-Majima, Naoko and Nishimoto, Shinji and Majima, Kei},
  journal={BiorXiv},
  pages={2023--01},
  year={2023},
  publisher={Cold Spring Harbor Laboratory}
}

@article{perich2025neural,
  title={A neural manifold view of the brain},
  author={Perich, Matthew G and Narain, Devika and Gallego, Juan A},
  journal={Nature Neuroscience},
  pages={1--16},
  year={2025},
  publisher={Nature Publishing Group US New York}
}

@inproceedings{dai2021manifold,
  title={Manifold matching via deep metric learning for generative modeling},
  author={Dai, Mengyu and Hang, Haibin},
  booktitle={Proceedings of the IEEE/CVF International Conference on Computer Vision},
  pages={6587--6597},
  year={2021}
}

@inproceedings{shao2018riemannian,
  title={The riemannian geometry of deep generative models},
  author={Shao, Hang and Kumar, Abhishek and Thomas Fletcher, P},
  booktitle={Proceedings of the IEEE Conference on Computer Vision and Pattern Recognition Workshops},
  pages={315--323},
  year={2018}
}

@article{sorscher2022neural,
  title={Neural representational geometry underlies few-shot concept learning},
  author={Sorscher, Ben and Ganguli, Surya and Sompolinsky, Haim},
  journal={Proceedings of the National Academy of Sciences},
  volume={119},
  number={43},
  pages={e2200800119},
  year={2022},
  publisher={National Academy of Sciences}
}

@article{badre2021dimensionality,
  title={The dimensionality of neural representations for control},
  author={Badre, David and Bhandari, Apoorva and Keglovits, Haley and Kikumoto, Atsushi},
  journal={Current Opinion in Behavioral Sciences},
  volume={38},
  pages={20--28},
  year={2021},
  publisher={Elsevier}
}

@article{park2023understanding,
  title={Understanding the latent space of diffusion models through the lens of riemannian geometry},
  author={Park, Yong-Hyun and Kwon, Mingi and Choi, Jaewoong and Jo, Junghyo and Uh, Youngjung},
  journal={Advances in Neural Information Processing Systems},
  volume={36},
  pages={24129--24142},
  year={2023}
}

@article{ho2020denoising,
  title={Denoising diffusion probabilistic models},
  author={Ho, Jonathan and Jain, Ajay and Abbeel, Pieter},
  journal={Advances in neural information processing systems},
  volume={33},
  pages={6840--6851},
  year={2020}
}

@inproceedings{tang2024adaptivity,
  title={Adaptivity of diffusion models to manifold structures},
  author={Tang, Rong and Yang, Yun},
  booktitle={International Conference on Artificial Intelligence and Statistics},
  pages={1648--1656},
  year={2024},
  organization={PMLR}
}

@book{boumal2023introduction,
  title={An introduction to optimization on smooth manifolds},
  author={Boumal, Nicolas},
  year={2023},
  publisher={Cambridge University Press}
}

@article{hotelling1933analysis,
  title={Analysis of a complex of statistical variables into principal components.},
  author={Hotelling, Harold},
  journal={Journal of educational psychology},
  volume={24},
  number={6},
  pages={417},
  year={1933},
  publisher={Warwick \& York}
}

@article{abdi2010principal,
  title={Principal component analysis},
  author={Abdi, Herv{\'e} and Williams, Lynne J},
  journal={Wiley interdisciplinary reviews: computational statistics},
  volume={2},
  number={4},
  pages={433--459},
  year={2010},
  publisher={Wiley Online Library}
}

@article{hoerl1970ridge,
  title={Ridge regression: Biased estimation for nonorthogonal problems},
  author={Hoerl, Arthur E and Kennard, Robert W},
  journal={Technometrics},
  volume={12},
  number={1},
  pages={55--67},
  year={1970},
  publisher={Taylor \& Francis}
}

@article{rumelhart1986learning,
  title={Learning representations by back-propagating errors},
  author={Rumelhart, David E and Hinton, Geoffrey E and Williams, Ronald J},
  journal={nature},
  volume={323},
  number={6088},
  pages={533--536},
  year={1986},
  publisher={Nature Publishing Group UK London}
}

@article{hu2022lora,
  title={Lora: Low-rank adaptation of large language models.},
  author={Hu, Edward J and Shen, Yelong and Wallis, Phillip and Allen-Zhu, Zeyuan and Li, Yuanzhi and Wang, Shean and Wang, Lu and Chen, Weizhu and others},
  journal={ICLR},
  volume={1},
  number={2},
  pages={3},
  year={2022}
}

@article{allen2022massive,
  title={A massive 7T fMRI dataset to bridge cognitive neuroscience and artificial intelligence},
  author={Allen, Emily J and St-Yves, Ghislain and Wu, Yihan and Breedlove, Jesse L and Prince, Jacob S and Dowdle, Logan T and Nau, Matthias and Caron, Brad and Pestilli, Franco and Charest, Ian and others},
  journal={Nature neuroscience},
  volume={25},
  number={1},
  pages={116--126},
  year={2022},
  publisher={Nature Publishing Group US New York}
}

@inproceedings{rombach2022high,
  title={High-resolution image synthesis with latent diffusion models},
  author={Rombach, Robin and Blattmann, Andreas and Lorenz, Dominik and Esser, Patrick and Ommer, Bj{\"o}rn},
  booktitle={Proceedings of the IEEE/CVF conference on computer vision and pattern recognition},
  pages={10684--10695},
  year={2022}
}

@article{lin2025reciprocalla,
  title={ReciprocalLA-LLIE: Low-light image enhancement with luminance-aware reciprocal diffusion process},
  author={Lin, Zhiqi and Chen, Wei and Xu, Jian and Zeng, Delu and Chen, Min},
  journal={Neurocomputing},
  pages={131438},
  year={2025},
  publisher={Elsevier}
}

@inproceedings{fu2017removing,
  title={Removing rain from single images via a deep detail network},
  author={Fu, Xueyang and Huang, Jiabin and Zeng, Delu and Huang, Yue and Ding, Xinghao and Paisley, John},
  booktitle={Proceedings of the IEEE conference on computer vision and pattern recognition},
  pages={3855--3863},
  year={2017}
}

@article{genovese2012manifold,
  title={Manifold estimation and singular deconvolution under Hausdorff loss},
  author={Genovese, Christopher R and Perone-Pacifico, Marco and Verdinelli, Isabella and Wasserman, Larry},
  year={2012}
}

@inproceedings{fefferman2018fitting,
  title={Fitting a putative manifold to noisy data},
  author={Fefferman, Charles and Ivanov, Sergei and Kurylev, Yaroslav and Lassas, Matti and Narayanan, Hariharan},
  booktitle={Conference On Learning Theory},
  pages={688--720},
  year={2018},
  organization={PMLR}
}

@article{fefferman2025fitting,
  title={Fitting a manifold of large reach to noisy data},
  author={Fefferman, Charles and Ivanov, Sergei and Lassas, Matti and Narayanan, Hariharan},
  journal={Journal of Topology and Analysis},
  volume={17},
  number={02},
  pages={315--396},
  year={2025},
  publisher={World Scientific}
}

@article{tipping1999probabilistic,
  title={Probabilistic principal component analysis},
  author={Tipping, Michael E and Bishop, Christopher M},
  journal={Journal of the Royal Statistical Society Series B: Statistical Methodology},
  volume={61},
  number={3},
  pages={611--622},
  year={1999},
  publisher={Oxford University Press}
}

@article{hornik1990universal,
  title={Universal approximation of an unknown mapping and its derivatives using multilayer feedforward networks},
  author={Hornik, Kurt and Stinchcombe, Maxwell and White, Halbert},
  journal={Neural networks},
  volume={3},
  number={5},
  pages={551--560},
  year={1990},
  publisher={Elsevier}
}

@InProceedings{mindbridge2024,
    author    = {Wang, Shizun and Liu, Songhua and Tan, Zhenxiong and Wang, Xinchao},
    title     = {MindBridge: A Cross-Subject Brain Decoding Framework},
    booktitle = {Proceedings of the IEEE/CVF Conference on Computer Vision and Pattern Recognition (CVPR)},
    month     = {June},
    year      = {2024},
    pages     = {11333-11342}
}

@inproceedings{radford2021learning,
  title={Learning transferable visual models from natural language supervision},
  author={Radford, Alec and Kim, Jong Wook and Hallacy, Chris and Ramesh, Aditya and Goh, Gabriel and Agarwal, Sandhini and Sastry, Girish and Askell, Amanda and Mishkin, Pamela and Clark, Jack and others},
  booktitle={International conference on machine learning},
  pages={8748--8763},
  year={2021},
  organization={PmLR}
}

@article{song2020denoising,
  title={Denoising diffusion implicit models},
  author={Song, Jiaming and Meng, Chenlin and Ermon, Stefano},
  journal={arXiv preprint arXiv:2010.02502},
  year={2020}
}

@article{li2025neuraldiffuser,
  title={Neuraldiffuser: Neuroscience-inspired diffusion guidance for fmri visual reconstruction},
  author={Li, Haoyu and Wu, Hao and Chen, Badong},
  journal={IEEE Transactions on Image Processing},
  volume={34},
  pages={552--565},
  year={2025},
  publisher={IEEE}
}

@article{ma2025brainclip,
  title={BrainCLIP: Brain representation via CLIP for generic natural visual stimulus decoding},
  author={Ma, Yongqiang and Liu, Yulong and Chen, Liangjun and Zhu, Guibo and Chen, Badong and Zheng, Nanning},
  journal={IEEE Transactions on Medical Imaging},
  volume={44},
  number={10},
  pages={3962--3972},
  year={2025},
  publisher={IEEE}
}

\vfill

\end{document}